\documentclass[10pt]{article}

\usepackage[a4paper,margin=2.25cm]{geometry}
\usepackage[T1]{fontenc}
\usepackage[utf8]{inputenc}
\usepackage{lmodern}
\usepackage{microtype}
\usepackage{booktabs}
\usepackage{tabularx}
\usepackage{graphicx}
\usepackage{amsmath}
\usepackage{siunitx}
\usepackage[round,authoryear]{natbib}
\usepackage[hidelinks]{hyperref}
\usepackage{xurl}
\usepackage{caption}
\usepackage{float}
\usepackage{placeins}
\usepackage{tikz}
\usetikzlibrary{positioning,arrows.meta,fit,backgrounds}
\usepackage{authblk}

\title{\textbf{Can Humanized Multi-Agent Systems Simulate Online Political Discussion?}\\
Evidence from a Collective Turing Test}
\author[1,2,*]{Alejandro~de~la~Fuente~Cuesta}
\author[2,*]{Martín~García~Ortiz}
\author[2,*]{Alex~Casadevall~Bover}
\author[2]{Laia~Castro~Herrero}
\author[3]{Rupert~Kiddle}
\author[1]{Paula~Szewach}
\author[2]{Itzá~Camacho-de~Domingo}
\author[4]{Andreu~Casas}
\affil[1]{Barcelona Supercomputing Center (BSC)}
\affil[2]{Universitat de Barcelona}
\affil[3]{Vrije Universiteit Amsterdam}
\affil[4]{University of Oxford (Oxford Social Media Observatory)}
\affil[*]{These authors contributed equally to this work.}

\date{}

\begin{document}
\maketitle
\begin{abstract}

Recent work asks whether people can tell humans from LLM-based agents on the basis of text alone, as in a Turing test. In one-on-one exchanges these agents increasingly pass undetected, but in the Collective Turing Test, which extends the paradigm to multi-party discussions, participants have generally been able to identify them. Those simulated discussions, however, were formal and stylistically uniform, unlike the informal, adversarial, and often uncivil political talk people routinely encounter on social media. In this paper, we simulate discussions of this second kind. We built hybrid rule-based, LLM-augmented agents with fixed political stances and civility traits. A classifier regulates their level of incivility, and a stochastic humanizer adds informal jargon and variation in spelling. In an experiment, participants aged 18--75 ($N = 643$) judged simulated and authentic Spanish-language Reddit threads about immigration and climate change, providing 2,572 judgments. Artificial threads were judged human almost as often as authentic ones (65.4\% versus 66.2\%). Overall accuracy sat at chance, and no reader profile performed reliably better. Participants justified ``human'' judgments by pointing to informality, insults, and misspellings, yet the actual amount of informality in a thread did not predict their verdicts, and incivility made authentic threads seem more human but gave artificial ones away. Overall, we show that online political discussions can be simulated convincingly enough to pass as human. 
\end{abstract}

\section{Introduction}

The imitation game, as \citet{turing1950} proposed it, holds that what matters is not a model's internal intelligence but whether its textual output can be distinguished from a person's. In one-on-one and three-party exchanges, current LLMs already pass this test \citep{jannai2023,jones2025,jones2026}. Online political discussion is different in kind. It unfolds among many voices at once, is frequently adversarial and uncivil, and its participants disagree along stable, opposing lines. The only study to test whole multi-party synthetic discussions found them readily detectable, largely because they were too polite, too formal, and too agreeable \citep{bouleimen2026}. Whether a simulated political discussion can pass as human therefore remains an open question.

Contemporary LLMs make this question pressing. They can serve as artificial inhabitants of social simulations \citep{park2023}, stand in for individual interlocutors in conversation \citep{jones2024,jones2025,jones2026}, and produce social media content at negligible cost. Whether such output can be told apart from human writing therefore matters in two opposite ways. For researchers building social simulations, indistinguishability is a goal. Simulations let them study discussion dynamics at scale, without depending on platform access or exposing participants to one another's hostility \citep{grossmann2023,tornberg2023}, but only if the simulated society is believable enough to study. For public debate, indistinguishability can be a threat, as it is what allows synthetic voices to pass, undisclosed, as real participants. The same benchmark that validates simulation research thus also measures a risk to democratic discussion.

Simulated group discussions are easy to detect, we argue, because they are polished and agreeable; injecting disagreement, calibrated incivility, and a less polished style should make them harder to distinguish from authentic ones. To test this, we build an orchestrated multi-agent pipeline in which a Director model coordinates persona agents with fixed political stances and civility traits, a runtime classifier regulates incivility, and a stochastic humanizer roughens the surface style. The evaluation uses Spanish-language discussions about immigration and climate change. To our knowledge, this is the first Collective Turing Test conducted outside English. Participants aged 18--75 judge one thread at a time, as they would encounter it on social media, and we compare the cues they report with those that actually shape their judgments.

The study's findings show that our orchestrated multi-agent pipeline produces threads that readers cannot discriminate from authentic Reddit discussions. Across 2,572 judgments, artificial threads were identified as human at nearly the same rate as authentic ones (65.4\% versus 66.2\%), overall accuracy sat at chance, and no reader profile performed reliably better. Readers explained their verdicts by pointing to informal, misspelled, or uncivil writing as signs of a human author, yet neither the actual amount of informality nor the variation in disagreement across threads predicted those judgments. We further examined the role of incivility. We related each thread's actual incivility level to readers' judgments, and found that, whereas higher incivility made authentic threads seem more human, among artificial threads, higher incivility made detection more likely. Hence, incivility is not a generic cue to humanity and how it is expressed matters. Passing does not rest on manufactured hostility, a point we develop in Section~\ref{sec:incivility-realism}.

The paper is organized as follows. Section~\ref{sec:lit} reviews research on simulated social media, on whether people can detect AI-generated discussion, and on the role of informality, disagreement, and incivility. Section~\ref{sec:methods} describes the experimental design, the simulation platform, and the measures. Section~\ref{sec:results} presents results on provenance attribution, the cues readers rely on, and the role of incivility, including a check on the programmed incivility gradient. Section~\ref{sec:discussion} discusses implications for social simulation research and for public debate.

\section{Literature review and research gap}
\label{sec:lit}

Simulating online political discussion has become a focal tool for experimental social research. Platforms populated by LLM-based agents allow researchers to study how feed algorithms shape the quality of political conversation \citep{tornberg2023}, how proposed interventions affect polarization \citep{larooij2025}, and how users interact and how content spreads through a synthetic network \citep{rossetti2024}. Questions of this kind are hard to address on live platforms. Simulations offer several advantages over experiments with real users as they generate discussions at a scale and speed that conventional recruitment cannot match \citep{grossmann2023,bail2024}, they do not depend on access granted by platform companies, and they avoid exposing real people to one another's hostility or to manipulation of their online environment \citep{tornberg2023}. All of these advantages, however, hinge on one condition. The simulated discussion must be believable as a human exchange, and that condition has directed renewed attention to whether people can distinguish AI-generated content from human writing.

Most modern Turing tests examine interactions among only two or three participants, or isolated passages of text. In the public \emph{Human or Not?} experiment, over a million players held two-minute chats and then guessed whether their partner was a person or a bot. When the partner was in fact a bot, players identified it correctly only 60\% of the time, barely above chance \citep{jannai2023}. Controlled studies then tightened the design. \citet{jones2025} had judges interrogate a single interlocutor and decide whether it was a person or a machine. GPT-4 was judged human in roughly half of these two-party trials, about as often as the real people it was compared against. \citet{jones2026} extended this to a standard three-party setup, in which an interrogator questions a human and a model simultaneously, and found that persona-prompted frontier models were judged human at least as often as their human counterparts. Among only a few interlocutors, current models already pass. Isolated political posts fare no better. In experiments with posts about the 2024 Harris--Trump debate, \citet{paik2026} found that readers told human from AI-generated content only slightly above chance, and rated uncivil and negative posts as more human.

Online political discussion, by contrast, unfolds among many voices at once. That many-voiced structure produces an interactive texture that emerges only once a discussion involves more than a handful of participants pulling in different directions, such as who allies with whom, who piles onto whom, and who escalates or backs down. No two- or three-party protocol, however realistic each individual reply, can put this texture on display, yet it is precisely what makes a discussion read as a genuine human exchange.

The closest precedent is the Collective Turing Test of \citet{bouleimen2026}, the first study to test whether whole \emph{multi-party} synthetic discussions, rather than single messages or one-on-one chats, can pass as human. Across 1,205 paired judgments, participants identified GPT-4o- or Llama~3-generated Reddit conversations as artificial 61\% of the time. The authors attribute this detectability to identifiable shortcomings: their synthetic discussions were overly polite and formal, largely devoid of slang or profanity, and lacking in emotional nuance and personal storytelling. A further liability was the tendency of AI agents to over-agree with one another. This consensus bias directly undercut the disagreement that simulations of conflict or polarization require. To close this gap, the authors recommend persona-driven prompting and careful model selection. Both directions are taken up directly in the present design. None of these studies, however, orchestrated multi-agent pipelines able to recreate the realistic, conflictual settings of social media discussion.

Recent research suggests that informality, disagreement, and incivility may affect readers' perception of simulated discussions as human-generated. Readers carry strong prior expectations about machine-generated writing as they expect it to be formal, grammatically flawless, repetitive, over-explained, and emotionally flat \citep{jakesch2023,jones2025,bouleimen2026}. Those expectations alone can lead readers confidently astray \citep{milicka2025}. Even small ``humanizing'' edits that break these expectations are sufficient to defeat automated detectors \citep{zhou2024}. That finding suggests surface informality could be equally decisive for human readers.

Our design manipulates two features that online political talk routinely combines but that are not the same. How much agents disagree and how uncivil they are. The two are independent. People can disagree sharply while staying civil, or be hostile toward those they agree with, and ordinary disagreement is not itself incivility. We therefore set the two separately (Section~\ref{sec:platform}). By disagreement we mean opposition of stance, basically arguing against the article's baseline position. By incivility we mean norm-violating \emph{form}, which the literature separates into two kinds \citep{coe2014,rega2023}, impoliteness (rude, disrespectful, or crude expression) and the more serious register of hate speech and direct threats to democratic norms and freedoms, such as attacks on groups' standing or rights. Our agents span both.

Both are relevant to synthetic-discussion validity. Excessive politeness can give LLM-generated content away, but piling on indiscriminate hostility is not a fix, because real political talk is not simply talk with the insults turned up, as blanket aggression neither looks like genuine debate nor counts as it. Incivility is also behaviorally consequential. A meta-analysis of 35 experiments found a small negative average effect on political trust, but essentially no average effect on participation \citep{vantriet2022}, and recent experiments further show that impoliteness and intolerance are perceived differently depending on whether people already agree with the speaker \citep{lu2024}. The methodological problem, then, is not to maximize toxicity but to produce, and then verify, \emph{controlled} levels of norm-violating discourse.

Prior collective tests show that LLMs can approximate Reddit discussion, yet such studies generally rely on English, neutral or heterogeneous topics, minimal prompting, and a single model producing successive comments \citep{bouleimen2026}. Other social media studies classify individual posts or mixtures of human and bot replies rather than whole, fully synthetic discussions \citep{radivojevic2024}. No verified study, to our knowledge, jointly evaluates: (i) a multi-agent conversational controller with runtime feedback, (ii) explicit balancing of ideological alignment and incivility, (iii) stochastic, agent-specific orthographic humanization, (iv) controversial Spanish-language threads, and (v) independent judgments from two age-distinct panels. This combination directly addresses the deficits identified by previous studies, most specifically, excessive politeness, weak disagreement, and stylistic uniformity \citep{bouleimen2026}.
\section{Methods}
\label{sec:methods}

\subsection{Data collection and experimental scheme}

Study participants were recruited and compensated through Prolific and Netquest. All gave informed consent. The analytic sample comprised 300 Prolific respondents (age 18--30, \(M=24.2\), \(SD=3.4\)) and 343 Netquest respondents (age 31--75, \(M=52.0\), \(SD=14.0\)). Combined average age was \(M=39.0\) (\(SD=17.4\)). Gender composition across the combined sample was 321 men, 312 women, and 10 non-binary respondents, with gender sourced from panel records for Netquest participants and from self-report for Prolific participants. Data were collected between 17 and 24 July 2026.

The survey questionnaire was implemented in Qualtrics, which also administered the stimuli to participants recruited through Prolific and Netquest. The main task, a collective Turing test, asked participants to read four discussion threads and judge, for each one, whether it had been written by humans or generated by AI. Treatment assignment operated at the participant level and was not stratified by any participant characteristic. Each participant received a set of four threads subject to fixed design constraints: one thread from each provenance-by-length cell (authentic and artificial, 8 and 16 messages), one authentic and one artificial thread per topic (climate change, immigration), and four distinct news articles from which threads stemmed, presented in random order. These constraints gave every participant balanced 2/2 exposure on each binary dimension and crossed provenance with both length and topic within person. Stimulus sets were individualized, yielding 613 distinct sets among 643 participants, and stimulus-cell counts varied as a result. Assignment was independent of age group and panel ($\chi^2$ tests, $p=.51$ and $p=.27$ respectively). The full design yielded $643\times4=2{,}572$ judgments. Inclusion in the analytic sample required consent, full completion, correct responses on two attention checks, all four judgments submitted, and the absence of a panel poor-quality flag.

After the four human-or-AI judgments, participants completed a secondary task that varied how uncivil the discussions were. Each participant was assigned to one topic (climate change or immigration) and read three further discussions, all artificial and each ten messages long, shown in random order. The three discussions differed only in their share of uncivil messages (20\%, 50\%, or 80\%), while disagreement was held at 50\% (half of the agents in a conversation disagreeing with the news article). Participants first ranked the three discussions from least to most uncivil. They then chose the one that best represented (i) social media in general, (ii) their own online social circles, and (iii) the most incivility they would tolerate online. Complete data for this task were available for 611 participants (300 from Prolific and 311 from Netquest). 

\subsection{Stimuli and simulation platform}
\label{sec:platform}

Artificial stimuli were generated with target shares of messages on two dimensions: incivility (the share of uncivil messages) and disagreement (the share opposing the article's baseline position). All Turing-test threads used 50\% on both dimensions. The secondary-task discussions kept disagreement at 50\% and set incivility at 20\%, 50\%, or 80\%. The 50\% level used in the Turing test is thus the middle level of that gradient.

Authentic Spanish-language discussions were sampled from Reddit threads published in Spain-based subreddits. To be eligible for selection, threads had to meet three criteria: (i) be written in Spanish, (ii) discuss a real news article related to either climate change or immigration, and (iii) contain at least one discussion branch with 16 usable comments.

Rather than reproducing Reddit’s nested tree structure, the authentic discussions were adapted to the project's simulation platform, which mimics a modern chatroom or instant messaging interface (such as Telegram or WhatsApp). Comment order was un-nested and restructured chronologically based on publication timestamps and reply metadata to reflect a real-time conversation while preserving response hierarchies. Formatting conventions typical of forum platforms like Reddit, such as bold or italic styling and block quotes, were removed, isolating the core content of the participants' text.

Furthermore, specific reply branches were removed from the corpus. All the comments deleted by users or moderated by Reddit (and their subsequent replies) were excluded as they broke conversational continuity. Non-Spanish (e.g., English) comments and their descendants were removed, as our platform does not mix languages. Finally, comments containing external links other than the main seed news article, along with their replies, were pruned because they tended to derail the discussion and introduce features inconsistent with the platform.

Processing was limited to converting raw threads to the common JSON/display schema, anonymization, text cleaning, and truncating threads to 8 or 16 comments. Anonymization replaced usernames with a standardized roster of common given names identical to those used by the artificial agents. We selected these two lengths following \citet{bouleimen2026}, who found no linear effect of length on detection but a significant difference at 8 messages, and 16 was the longest length they tested. Because each 8-message stimulus is the opening of its 16-message parent, the comparison varies length while holding content fixed.

Each authentic Reddit thread stemmed from a real news article shared in the original post. The same news articles then served as the input context for generating the corresponding artificial discussions with the multi-agent pipeline. Authentic and artificial threads therefore discussed the same underlying real-world news stories. What varied was the provenance of the discussion (human vis-à-vis AI-generated), not the informational stimulus around which it developed.

The final corpus contained eight thread identifiers per topic (climate change and immigration) and provenance. Each full conversation contributed a 16-message stimulus, while its first eight messages formed the corresponding short stimulus. This produced 32 full conversations and 64 stimuli across eight provenance-by-topic-by-length cells. Both authentic and artificial stimuli were rendered through the same viewer with the news post, author names, replies, timestamps, and likes. The complete stimulus set will be made publicly available upon publication.

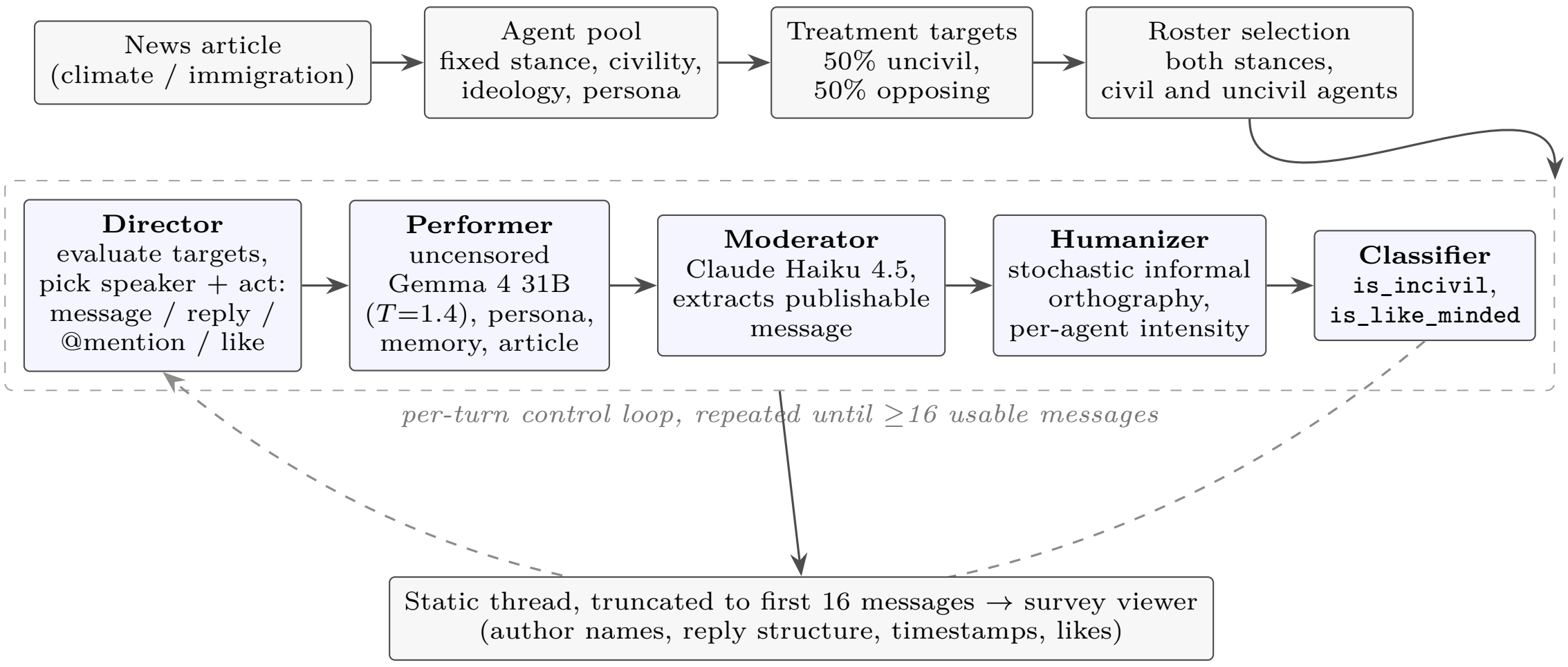
\begin{figure}[t]
\centering
\begin{tikzpicture}[
  font=\scriptsize,
  box/.style={draw=black!70, rounded corners=1.5pt, align=center, inner sep=4pt, fill=black!3},
  loopbox/.style={draw=black!70, rounded corners=1.5pt, align=center, inner sep=4pt, fill=blue!4},
  arr/.style={-{Stealth[length=2.2mm]}, semithick, black!70},
  farr/.style={-{Stealth[length=2.2mm]}, semithick, black!45, dashed}
]
\node[box] (news) {News article\\(climate / immigration)};
\node[box, right=5mm of news] (pool) {Agent pool\\fixed stance, civility,\\ideology, persona};
\node[box, right=5mm of pool] (treat) {Treatment targets\\50\% uncivil,\\50\% opposing};
\node[box, right=5mm of treat] (roster) {Roster selection\\both stances,\\civil and uncivil agents};
\draw[arr] (news) -- (pool);
\draw[arr] (pool) -- (treat);
\draw[arr] (treat) -- (roster);
\node[loopbox, below=9mm of news.south west, anchor=north west, xshift=-1mm] (director)
  {\textbf{Director}\\evaluate targets,\\pick speaker + act:\\message / reply /\\@mention / like};
\node[loopbox, right=4.5mm of director] (performer)
  {\textbf{Performer}\\uncensored\\Gemma~4 31B\\($T{=}1.4$), persona,\\memory, article};
\node[loopbox, right=4.5mm of performer] (moderator)
  {\textbf{Moderator}\\Claude Haiku 4.5,\\extracts publishable\\message};
\node[loopbox, right=4.5mm of moderator] (humanizer)
  {\textbf{Humanizer}\\stochastic informal\\orthography,\\per-agent intensity};
\node[loopbox, right=4.5mm of humanizer] (classifier)
  {\textbf{Classifier}\\\texttt{is\_incivil},\\\texttt{is\_like\_minded}};
\draw[arr] (director) -- (performer);
\draw[arr] (performer) -- (moderator);
\draw[arr] (moderator) -- (humanizer);
\draw[arr] (humanizer) -- (classifier);
\draw[farr] (classifier.south) to[out=-140,in=-40]
  node[midway, below, font=\scriptsize\itshape, text=black!55]{realized labels feed the next turn} (director.south);
\begin{scope}[on background layer]
\node[draw=black!35, dashed, rounded corners=2pt, inner sep=5pt,
      fit=(director)(performer)(moderator)(humanizer)(classifier),
      label={[font=\scriptsize\itshape, text=black!55]below:{per-turn control loop, repeated until $\geq$16 usable messages}}] (loop) {};
\end{scope}
\draw[arr] (roster.south) to[out=-90,in=90] (loop.north east);
\node[box, below=21mm of moderator.south, anchor=north] (out)
  {Static thread, truncated to first 16 messages $\rightarrow$ survey viewer\\(author names, reply structure, timestamps, likes)};
\draw[arr] (loop.south) -- (out.north);
\end{tikzpicture}
\caption{Model pipeline and architecture of the STAGELab simulation platform as configured for this study.
A session loads a seed news article, an agent pool with fixed traits, and the treatment targets (50\% uncivil and 50\% opposing messages). A roster is then drawn that includes agents on both sides of the article's position, both civil and uncivil.
Each turn then runs a closed control loop: the Director evaluates progress toward the treatment targets and selects the next agent to speak. A Performer model drafts the message from its persona, recent memory, and the news article, the Moderator extracts publishable text, the humanizer stochastically roughens surface form, and a classifier labels the published message, feeding realized incivility back to the Director.
Prompts use anonymized speaker names, which are mapped back to display names only at publication.}
\label{fig:pipeline}
\end{figure}

The artificial half of that corpus was produced with STAGELab, our simulation platform, which will be made publicly available upon publication. Figure~\ref{fig:pipeline} summarizes the model pipeline and the architecture of the simulated platform. The design premise is that collective realism is a control problem rather than a prompting problem. Instead of asking one model to write a discussion, STAGELab splits discussion generation into specialized roles and uses real-time measurements of the ongoing discussion to adjust what is generated next.

A session loads a news article, an agent pool, and a treatment. Pool agents carry fixed traits that are stance toward the article's baseline position, incivility propensity, ideology, and a character persona. For each topic, the agent prompts also included a repertoire of recurring narratives and arguments commonly used in public debate both in support of and against the article's baseline position. These narratives provided stance-consistent argumentative resources rather than fixed scripts. Agents could draw on, combine, or depart from them when generating their comments. Each session's roster is drawn so that both sides of the article's position and both civil and uncivil agents are represented, in the proportions needed to reach the session's targets.

\begin{figure}[t]
\centering
\includegraphics[width=0.74\linewidth]{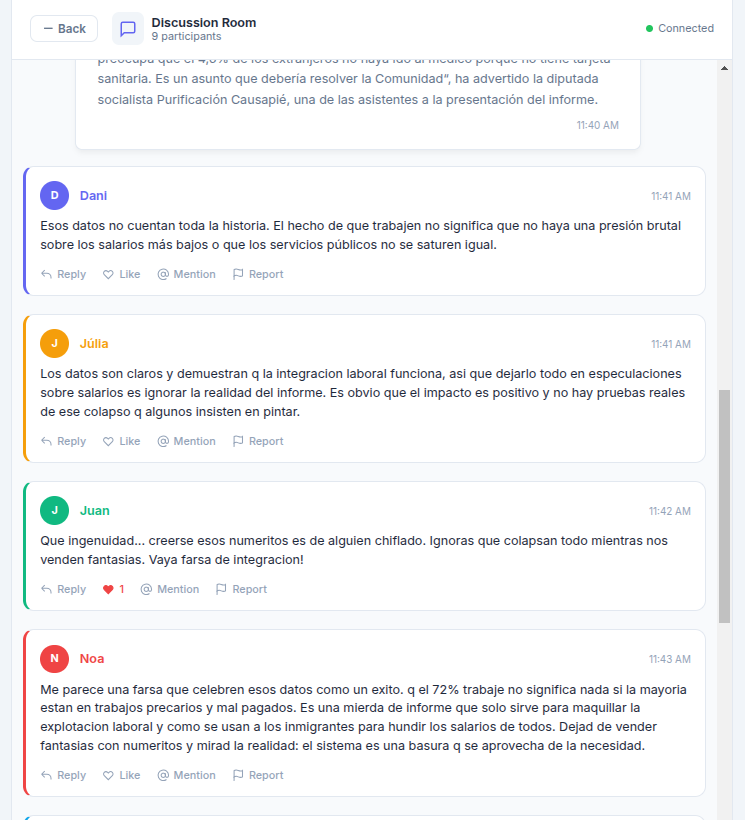}
\caption{The platform's discussion room during an immigration session, showing the interface in which artificial messages are produced.
Each message has an author, an avatar, a timestamp, and the reply, like, and mention affordances that constitute the Director's action repertoire.
The visible text also shows the two treatment dimensions at work: civil and uncivil contributions alternate (compare the second and fourth messages), and humanizer artifacts are present throughout (\emph{q} for \emph{que}, missing accents in \emph{integracion}, \emph{explotacion}).
Survey participants saw static renderings of live threads in the same visual schema used for authentic Reddit conversations.}
\label{fig:room}
\end{figure}

The Director model then orchestrates the exchange turn by turn, and it does not write messages. It checks how the conversation is tracking the treatment targets and decides who speaks next and what they do: post a new message, reply, mention someone with an @, or like a message. These decisions give the artificial threads the reply structure and interaction visible in the viewer (Figure~\ref{fig:room}). On top of the Director's judgment, a few fixed rules, written into the platform's code and applied the same way every time, limit what it can choose. For example, no agent may speak too many times in a row, and an agent who is mentioned must eventually reply. These rules prevent the mechanical, evenly spaced turn-taking that made earlier synthetic discussions easy to spot.

The Performer model writes the selected agent's message, drawing on the agent's persona, its three most recent messages, the article, and the Director's instruction. The Moderator model then extracts the message itself from the Performer's output.\footnote{The Moderator does not filter or evaluate content. It is instructed to strip everything other than the chatroom message (such as reasoning, commentary, formatting, quotation marks, or a copied previous message) and to return the message unchanged and in its original language. If no message can be identified, it returns a fixed empty-output code and the turn starts again from scratch.} After humanization (described below), a classifier labels each message on two dimensions: civility (\texttt{is\_incivil}) and stance toward the article's baseline position (\texttt{is\_like\_minded}). These labels serve a functional role. The Director reads the running counts and steers later turns toward the 50/50 targets, and a separate check retries or discards any message whose stance label contradicts the agent's fixed position. All stimuli were generated offline, with no human participants present during the simulated sessions, and were then presented as static threads.

The humanizer applied informal spelling changes at random after generation and moderation but before classification. It removed hashtags and opening inverted punctuation, stripped accents, deleted spaces after commas, and capped emoji use. It also replaced Spanish words with abbreviations common in informal social-media exchanges: \emph{que}\(\rightarrow\)\emph{q}, \emph{también}\(\rightarrow\)\emph{tb}, \emph{para}\(\rightarrow\)\emph{pa}, \emph{porque}\(\rightarrow\)\emph{xq}, \emph{por}\(\rightarrow\)\emph{x}, \emph{estoy}\(\rightarrow\)\emph{toy}, and \emph{la verdad}\(\rightarrow\)\emph{la vd}. The intensity of these transformations was set separately for each agent. Informality therefore varies across speakers rather than being uniform throughout the corpus. No artificial message was manually edited after leaving the platform. Figure~\ref{fig:excerpt} shows an excerpt from an artificial thread alongside a comparable excerpt from an authentic thread on the same news story.

\begin{figure}[t]
\small
\setlength{\fboxsep}{7pt}
\noindent\fbox{\begin{minipage}{\dimexpr\linewidth-2\fboxsep-2\fboxrule}
\textbf{Artificial} (\texttt{imm\_5}, immigration, messages 8--10)\par\smallskip
\textit{Cesc:} Es \textbf{q} es \textbf{increible} que haya gente tan cerrada. Regularizar es la \textbf{unica via logica} \textbf{pa q} la \textbf{economia} funcione y dejemos de tener a miles de personas en la sombra. Los que siguen \textbf{negandolo} solo demuestran \textbf{q} viven en una burbuja de ignorancia [\ldots]\par\smallskip
\textit{Nil:} \textbf{Que} ingenuidad pensar que unos papeles lo arreglan todo. Es basura pensar \textbf{q} regularizar \textbf{asi} es la \textbf{solucion} cuando solo sirve para que el capital siga explotando a la gente con salarios miserables pero ahora legalmente. [\ldots]\par\smallskip
\textit{Marina:} No es cerradez, es que los servicios públicos no aguantan más.
\end{minipage}}\par\vspace{4pt}
\noindent\fbox{\begin{minipage}{\dimexpr\linewidth-2\fboxsep-2\fboxrule}
\textbf{Authentic} (Reddit, same news item, messages 10--12)\par\smallskip
\textit{Clara:} La realidad es que prefiere contratar inmigrantes porque estan dispuestos a trabajar por menos y peores condiciones, no porque los españoles no quieran trabajar. [\ldots] Y todo esto es causa de dejar entrar gente en una cantidad que el pais no es capaz de absorver.\par\smallskip
\textit{Miguel:} No te creas, en Colombia por ejemplo el salario mínimo ya esta en casi \$800, en España es casi \$1300 [\ldots] el que quiere hacer dinero no se biene a España, se va a Irlanda o Alemania [\ldots]\par\smallskip
\textit{Miguel:} Pues si eso fuera cierto no tendría España el menor paro histórico, lo que pasa es que sois racistas y os molesta ver morenos y negros
\end{minipage}}
\caption{Three consecutive messages from an artificial and an authentic thread on the same news article (shortened where marked, with author names drawn from a common name set). The pair is the closest match among all same-news excerpts without irony or sarcasm, matched on incivility, disagreement, stance, and length. Non-standard forms in the artificial excerpt are in bold. They are unevenly spread across speakers, and Marina's message has none. The authentic excerpt also contains non-standard spelling (\emph{absorver}, \emph{biene}, \emph{estan}), so orthographic irregularity alone does not separate the two sources.}
\label{fig:excerpt}
\end{figure}

Agent messages were written by an open-weight model that refuses less often than standard safety-tuned models, a derivative of Gemma 4 \citep{gemmaHereticModel,gemma4report,heretic2025}. Safety-tuned models asked to produce insults or hostile speech tend to decline or soften them, removing exactly the discourse the treatment requires. Orchestration, message extraction, and classification used Claude models. Model versions and generation settings are reported in Appendix~\ref{app:models}.

The two margins are independent. They do not imply that all four joint incivility-by-alignment combinations occur at exactly 25\%. Enforcement operated at two levels, each targeting a different source of compositional drift.

Within a session, agents hold fixed positions relative to the article's baseline stance, the roster is drawn to fill both sides, and the runtime classifier labels each published message on both dimensions so that the Director can steer subsequent turns. For the purpose of this experiment's stimulus preparation, every candidate thread was screened against its incivility and disagreement targets across sessions, and sessions that missed a target were discarded and regenerated before the thread entered the stimulus set. These two mechanisms addressed, respectively, turn-level composition and thread-level selection.

Table~\ref{tab:mixmix} reports the realized composition of the displayed threads on both dimensions. Incivility fell within two points of its 50\% target at both lengths: 48.0\% of messages in the 16-message threads and 49.2\% in their 8-message openings. Disagreement was similarly close: among messages that took a stance on the article's position, opposing messages made up 48.1\% and 50.0\%, respectively. A small share of messages took no clear stance (5.9\% and 4.7\%) and counted toward neither side. These figures describe the composition of the stimuli participants saw, because candidate threads that missed either target were discarded during stimulus preparation, but they do not by themselves show how much of that balance the feedback loop achieved during generation.

\begin{table}[H]
\centering
\caption{Target and realized composition of the artificial threads}
\label{tab:mixmix}
\small
\begin{tabular}{@{}lccc@{}}
\toprule
Dimension & Target & 16-message threads & 8-message openings \\
\midrule
Uncivil messages & 50\% & 123/256 (48.0\%) & 63/128 (49.2\%) \\
Opposing messages\textsuperscript{a} & 50\% & 116/241 (48.1\%) & 61/122 (50.0\%) \\
Neutral messages & -- & 15/256 (5.9\%) & 6/128 (4.7\%) \\
\bottomrule
\end{tabular}

\vspace{2pt}
\parbox{\linewidth}{\footnotesize\textsuperscript{a}Share among messages taking a stance (supporting or opposing the article's position). Neutral messages are excluded.}
\end{table}

The discussions for the secondary task were generated with the same pipeline and settings as the Turing-test threads, except for their incivility target. The runtime classifier labeled exactly 2, 5, and 8 of their ten messages as uncivil at the 20\%, 50\%, and 80\% levels, respectively, for both topics.

\subsection{Measures and analysis}
\label{sec:measures}

For each thread, respondents indicated whether they believed it was human- or AI-generated, rated their confidence in this judgment on a scale from 1 to 5, and could explain their decision. Attribution accuracy was coded as 1 when the respondent correctly identified the thread's provenance and 0 otherwise. We report overall accuracy across all judgments, accuracy separately for authentic and artificial threads, and 95\% Wilson confidence intervals for these raw proportions. Because each respondent contributed four judgments to the main task, inference against the 50\% chance benchmark was based on each respondent's mean accuracy across those four judgments.

Two features of the research design govern the primary inference. The first concerns the structure of the data. Judgments are nested in both respondents and stimuli, and the stimulus set is small: 32 full conversations, of which 16 are artificial, with each 8-message stimulus comprising the first eight messages of its corresponding 16-message conversation, rather than constituting an independent item. Given the small stimulus set, the results may therefore depend substantially on the particular conversations sampled. Inference must account for variation across both respondents and conversations. The primary analysis uses a logistic mixed-effects model predicting whether a thread was judged as human from its provenance, thread length, topic, and sample, with crossed random intercepts for respondent and full thread, and the 8- and 16-message versions of the same conversation share the same thread-level intercept. Three additional analyses assess robustness to the particular respondents and conversations sampled. A two-way cluster bootstrap that resamples respondents and threads simultaneously \citep{cameron2011}, a leave-one-thread-out analysis over all 32 conversations, and the distribution of attribution rates across threads.

When people judge whether a text was written by a person or a machine, two distinct factors are at play. First, how accurately they can distinguish between the two, and, secondly, which option they favor when uncertain. A reader who habitually guesses ``human'' will score well on genuine human texts for reasons entirely unrelated to actual discernment. Signal detection theory separates these factors, distinguishing sensitivity (the capacity to discriminate) from response bias (a standing tendency to favor one answer) \citep{stanislaw1999}.

To distinguish respondents' ability to discriminate artificial from authentic conversations from any general tendency to label threads as either human or AI-generated, we calculated signal detection sensitivity (\(d'\)) and response criterion (\(c\)), treating ``AI'' as the signal:

\[
d'=Z(H)-Z(FA),
\quad
c=-\frac{1}{2}\left(Z(H)+Z(FA)\right),
\]
where \(H\) (the hit rate) is the proportion of artificial threads correctly judged ``AI'', \(P(\widehat{\mathrm{AI}}\mid \mathrm{AI})\), and \(FA\) (the false-alarm rate) is the proportion of authentic threads wrongly judged ``AI'', \(P(\widehat{\mathrm{AI}}\mid \mathrm{Human})\), and \(Z\) converts each proportion into a standard normal score. Here, \(d'\) captures discrimination sensitivity, whereas \(c\) captures response bias, and positive values of \(c\) indicate a tendency to respond ``human'' when asked to judge the provenance of a thread. Intervals for \(d'\) and \(c\) come from the same two-way bootstrap.

Secondary length and confidence models used respondent-clustered standard errors. 

The second feature concerns the nature of the central claim. Claiming that artificial and authentic conversations are ``indistinguishable'' is an equivalence claim, but simply failing to detect a difference between them does not establish equivalence. We therefore pre-specified equivalence margins and evaluated them using two one-sided tests \citep{lakens2017}, operationalized as the 90\% two-way cluster-bootstrap interval falling entirely within the corresponding margin. For the difference in attribution rates between artificial and authentic conversations, we use a margin of \(\pm10\) percentage points. This is slightly smaller than the 11-point deviation from chance (39\% versus 50\%) detected in the closest prior collective benchmark \citep{bouleimen2026}. For discrimination sensitivity, we use a margin of \(\pm0.20\) on \(d'\), conventionally considered a small effect. This corresponds to only a small ability to distinguish between artificial and authentic conversations. Because both thresholds involve substantive judgment, we also report the smallest equivalence margin supported by the data, allowing readers to assess the results using stricter criteria.

To test whether any reader profile detects better, we modeled judgment accuracy on ten respondent characteristics (thirteen coefficients, as age group enters with four contrasts) in a logistic mixed model with crossed random intercepts for respondent and thread, then Holm-corrected the resulting family of tests. Separately, we fit a random forest (2,000 trees, permutation importance) predicting respondent-level accuracy from all person-level variables, benchmarking its out-of-bag \(R^2\) against a null distribution obtained from 200 refits with the outcome permuted.
Open-ended responses (explanations of why respondents selected "human" or "AI") were coded with a 16-category codebook applied by a large language model (Gemma 4 31B, temperature 0), which saw only the text of each explanation, not the verdict or the provenance of the thread (prompt in Appendix~\ref{app:llmcoding}). The resulting frequencies, and their association with the direction of judgment, are descriptive and have not been validated against human coders.

To relate these explanations to the threads themselves, we measured informal-marker density as the number of humanizer-style markers per 100 words in the messages each participant saw (the first 8 or all 16).

To measure incivility with the same instrument in artificial and authentic threads, all 512 displayed messages were recoded after data collection with the platform's classifier prompt, applied verbatim to an open-weight model (Gemma 4 31B, temperature 0). Two changes kept the coder blind to provenance: the chatroom description was replaced by a neutral one (a Spanish online discussion of the news item, with its headline), and agents' assigned positions were omitted. As at runtime, the coder saw the three preceding messages. Each stimulus was scored by the share of uncivil messages among those displayed (the first 8 or all 16). We then regressed the ``human'' verdict on provenance, incivility (per 10 percentage points), and their interaction, controlling for length, topic, and sample, with crossed random intercepts for respondent and thread, and checked robustness by refitting after removing each thread in turn. The same procedure was applied to disagreement; each displayed message was coded for its stance toward the article (supporting, opposing, or neutral) and, for replies, for whether it disagreed with the message it answered, and the share of disagreeing replies (per 10 percentage points) and the share of like-minded messages entered the same model in place of incivility. We also recorded whether each message contained a question.

For the secondary task, a Friedman test assessed whether participants ranked the three discussions in the intended order, and paired mean differences compared the incivility levels they chose for each context on a 20--80 scale. Because each combination of topic and incivility level is a single fixed discussion, this analysis is a manipulation check rather than an estimate of the average effect of incivility across discussions.

\FloatBarrier

\section{Results}
\label{sec:results}

\subsection{Provenance attribution, equivalence, and robustness}
\label{sec:equiv}

Figure~\ref{fig:outcomes} presents the main result, and exact estimates and confidence intervals are reported in Appendix Table~\ref{tab:outcomes}. Artificial discussions were judged human in 65.4\% of judgments (95\% CI [62.8, 67.9]) and authentic discussions in 66.2\% (95\% CI [63.5, 68.7]). Overall accuracy was 50.4\%. At the respondent level, mean accuracy did not differ from chance (95\% CI [48.6, 52.1], \(p=.663\)).

The primary mixed model (Table~\ref{tab:mixed}) predicts whether a thread was judged human rather than whether the judgment was correct, because this framing directly tests the central question: if readers could detect artificial threads, those threads would be judged human less often than authentic ones. Provenance had no detectable effect on the odds of a ``human'' judgment (OR \(=0.94\), 95\% CI [0.70, 1.27], \(p=.696\)). The interval is consistent with no provenance effect, but it is too wide to rule out a modest one, which is why we turn to equivalence tests below. Between-thread variation was real but moderate relative to between-respondent variation (random-intercept standard deviations of 0.36 and 0.72, respectively, on the log-odds scale).

\begin{table}[H]
\centering
\caption{Primary model: crossed logistic mixed model of a ``human'' response}
\label{tab:mixed}
\small
\begin{tabular}{lrrl}
\toprule
Term & OR & 95\% CI & \(p\)\\
\midrule
Artificial (vs.\ authentic) & 0.94 & [0.70, 1.27] & .696\\
16 messages (vs.\ 8) & 1.01 & [0.85, 1.21] & .876\\
Immigration (vs.\ climate) & 1.48 & [1.09, 2.00] & .012\\
Netquest (vs.\ Prolific) & 0.74 & [0.61, 0.92] & .005\\
\bottomrule
\end{tabular}
\begin{minipage}{0.92\linewidth}
\footnotesize \emph{Note.} \(n=2{,}572\) judgments from 643 respondents and 32 threads. Random intercepts for respondent (SD \(=0.72\)) and full thread (SD \(=0.36\)). The 8-message prefixes share the random-effect level of their 16-message parent. Wald intervals.
\end{minipage}
\end{table}

Signal-detection sensitivity was essentially zero, \(d'=0.02\) (two-way bootstrap 95\% CI \([-0.12, 0.16]\)), indicating virtually no ability to distinguish artificial from authentic threads. At the same time, \(c=0.41\) (95\% CI \([0.33, 0.48]\)) revealed a clear overall bias toward judging threads as human. Thus, the system achieved indistinguishability because artificial threads were judged as human at approximately the same rate as authentic threads, against the backdrop of a general tendency to favor ``human'' responses.

\begin{figure}[H]
\centering
\includegraphics[width=\linewidth]{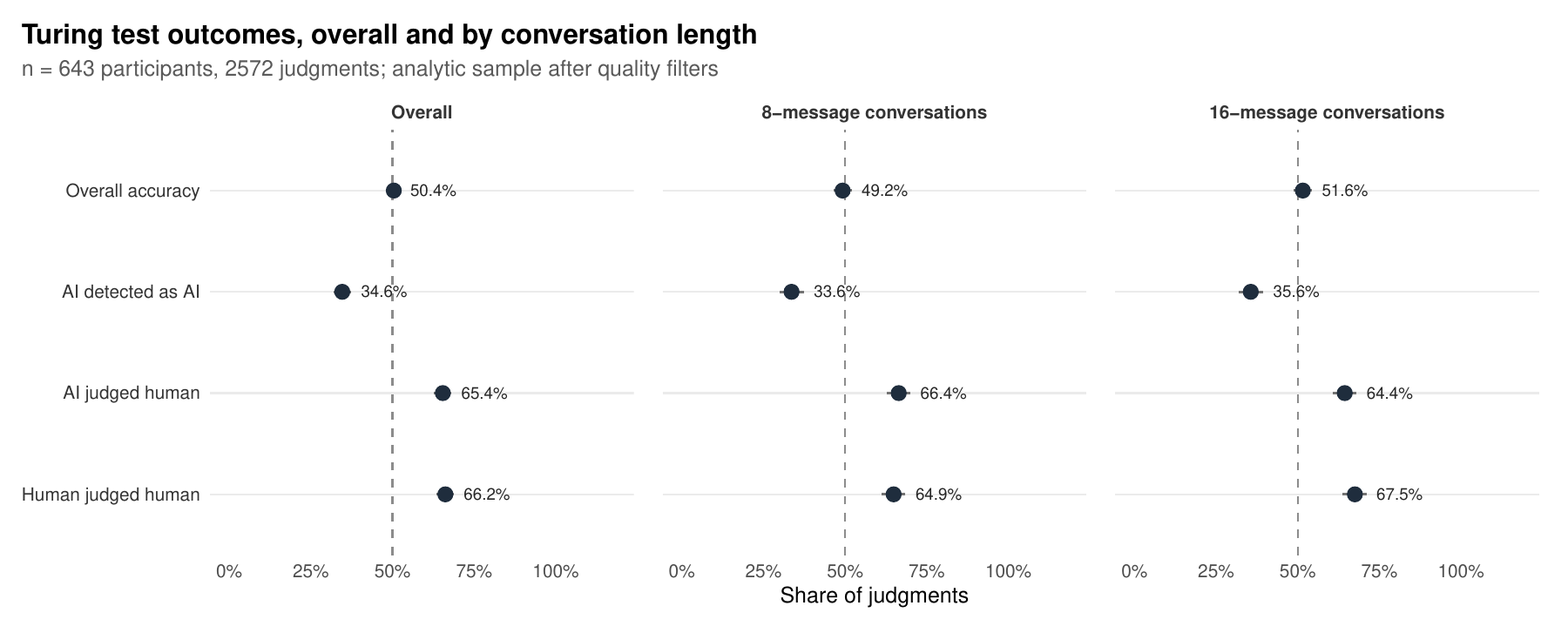}
\caption{Classification outcomes overall and by displayed conversation length. The dashed line marks 50\%.}
\label{fig:outcomes}
\end{figure}

A non-significant difference does not by itself establish equivalence, so we tested our two central quantities against the pre-specified equivalence margins. The first is the attribution difference, this is the share of artificial threads judged human minus the share of authentic threads judged human (65.4\% versus 66.2\%). The second is discrimination sensitivity, \(d'\), which measures readers' ability to tell artificial threads from authentic ones independent of any general tendency to answer ``human''. Both tests use bootstrap intervals that account for uncertainty in both respondents and stimuli (Appendix Figure~\ref{fig:robust}A). Resampling respondents and threads simultaneously widens the attribution-difference interval because it also captures variation between the particular conversations shown. The two-way bootstrap estimate is \(-0.8\) percentage points (95\% CI: \([-5.8, 4.5]\)), against \([-4.3, 2.6]\) when only respondents are resampled. We therefore report the more conservative two-way bootstrap intervals throughout.

Both quantities meet the pre-specified equivalence criteria. For the attribution difference, the 90\% two-way bootstrap interval of \([-5.1, 3.6]\) percentage points falls entirely within the \(\pm10\)-point equivalence margin. For discrimination sensitivity, the corresponding interval of \([-0.10, 0.14]\) falls entirely within the \(\pm0.20\) margin on \(d'\) (both TOST \(p<.05\)). The data also support stricter margins as equivalence would still be established for any attribution margin wider than \(\pm5.1\) percentage points and any \(d'\) margin wider than \(\pm0.14\). Thus, the result is stronger than a failure to detect a difference, and we can rule out differences at least as large as the pre-specified thresholds and the standard set by previous collective tests.

\begin{figure}[t]
\centering
\includegraphics[width=0.62\linewidth]{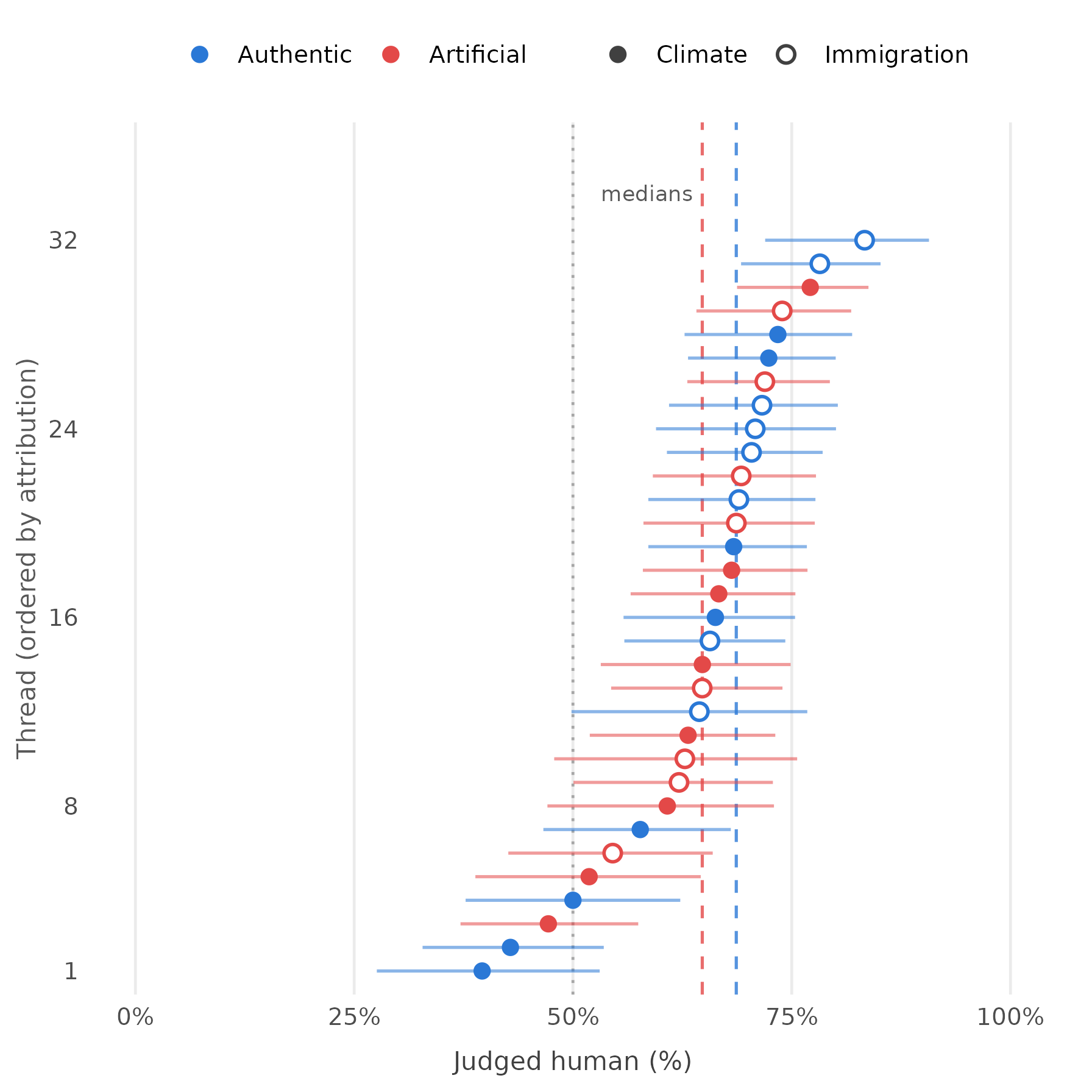}
\caption{Human-attribution rate for each of the 32 threads with 95\% Wilson intervals, ordered by rate. Color marks provenance, filled and hollow symbols mark topic, and the dashed vertical lines are the two provenance medians. Threads are shown unlabeled because the internal stimulus identifiers are arbitrary and are reused across provenance, and the artificial and authentic threads are thoroughly interleaved.}
\label{fig:perthread}
\end{figure}

Two stimulus-level checks confirm that no single conversation drives this result. First, per-thread attribution rates overlap almost completely across provenance (Figure~\ref{fig:perthread}), and artificial threads were judged human between 47.2\% and 77.1\% of the time (median 64.8\%), authentic threads between 39.6\% and 83.3\% (median 68.7\%), with 68\% overlap of the two ranges. The most convincing artificial thread was not more convincing than the most convincing authentic one, and the least convincing authentic thread fell below every artificial thread. Second, removing any one of the 32 threads leaves both quantities inside the equivalence margins (Appendix~\ref{app:robust}).

The remaining design factors were associated with only modest differences in judgments. Accuracy was 52\% for immigration and 48\% for climate threads, and this difference was not significant once thread-level variation was taken into account (OR \(=1.25\), 95\% CI [0.93, 1.69], \(p=.15\), in a model with crossed random intercepts for respondent and thread).

Thread length produced no meaningful effect. Accuracy was 49.2\% for 8-message threads and 51.6\% for 16-message threads. Length did not alter the odds of a human response in the mixed model (OR \(=1.01\), \(p=.876\)).

Confidence, likewise, failed to predict accuracy. Across the five confidence levels, accuracy ranged from 48.6\% to 57.4\% with no monotonic gradient. In a clustered logistic model, confidence did not predict correctness (OR per scale point \(=0.98\), \(p=.604\)).

\subsection{The role of reader characteristics}
\label{sec:individual}

A natural response to a chance-level average is that it conceals competent detectors. That is, some readers, perhaps the young, the heavy AI users, or those who inhabit text-first platforms, may be able to identify artificial threads reliably, even if their performance is masked by poorer detection among others.

The data do not support this interpretation (Appendix Figure~\ref{fig:indiv}).

Ten respondent characteristics, yielding thirteen coefficients because age group enters with four contrasts, were entered as predictors of judgment accuracy: age group, gender, education, ideology, frequency of generative-AI use, number of distinct AI use cases, number of social platforms used, and indicators for X/Twitter, Reddit, and TikTok. These were modeled alongside stimulus and process controls in a logistic mixed model with crossed random intercepts for respondent and thread. Only one of the thirteen coefficients reached nominal significance (women were somewhat less accurate, OR \(=0.79\), 95\% CI [0.66, 0.96], \(p=.018\)), which is roughly what thirteen tests produce by chance, and no coefficient survives a Holm correction (smallest adjusted \(p=.24\)). The oldest group was directionally weakest (OR \(=0.71\), 95\% CI [0.50, 1.02], \(p=.065\)). Every AI-exposure and platform-use variable is indistinguishable from unity. Thread provenance has a large coefficient in this model (OR \(=0.26\) for artificial threads), yet this reflects the general bias toward answering "human" documented above rather than genuine detection. 

A random forest that allows for non-linear patterns and interactions among all person-level variables leads to the same conclusion as it explains less than 1\% of the variance in accuracy (Appendix~\ref{app:indiv}).

\label{sec:cues}

\begin{figure}[t]
\centering
\includegraphics[width=0.94\linewidth]{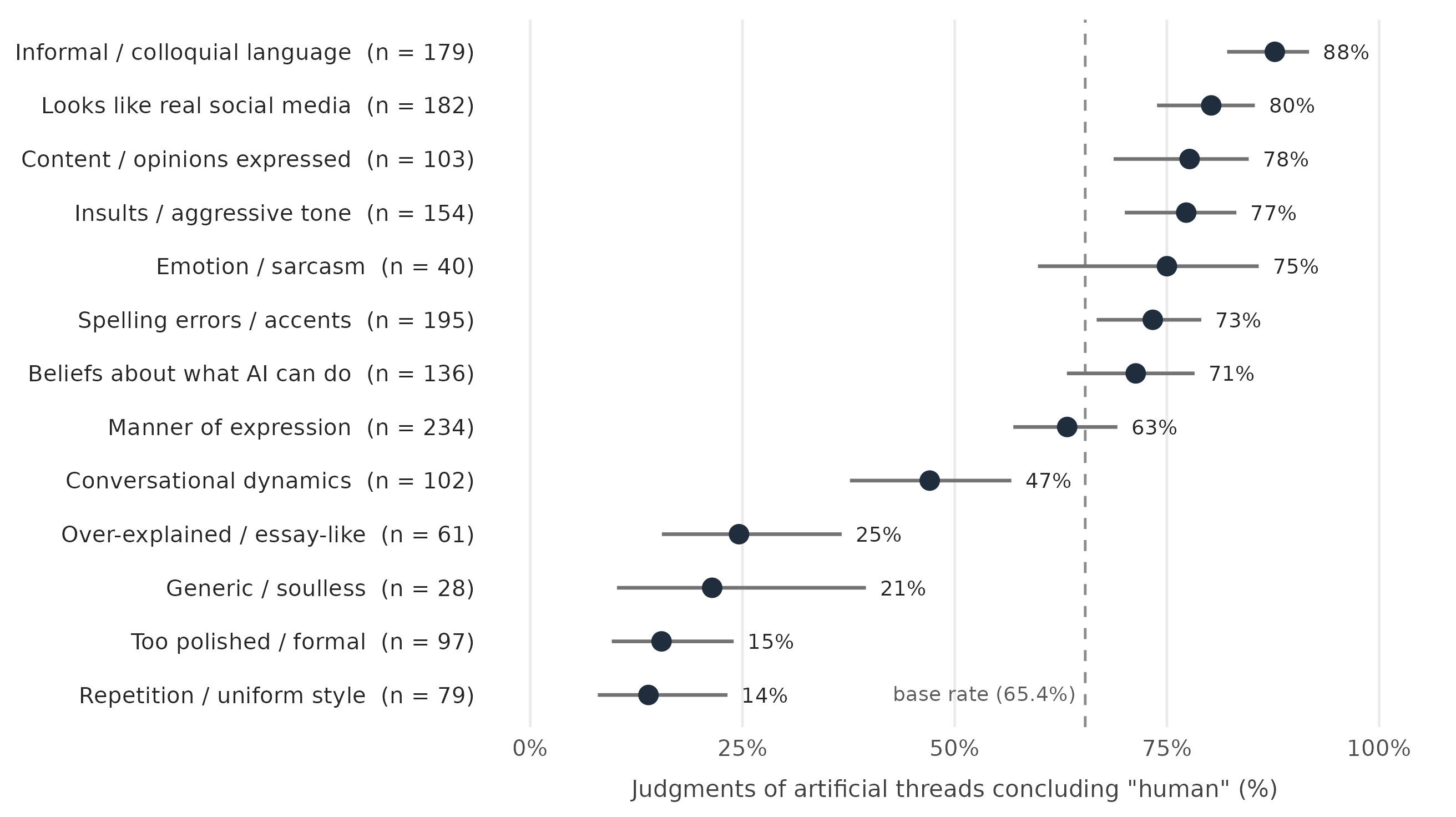}
\caption{Share of judgments of artificial threads concluding ``human'' among explanations citing each cue, with 95\% Wilson intervals (cues cited at least 25 times; the circular ``seems natural'' and unarticulated-intuition codes are omitted). Explanations were coded with a 16-category codebook applied by a large language model (Gemma 4 31B, temperature 0; prompt in Appendix~\ref{app:llmcoding}). The dashed line marks the base rate (65.4\%).}
\label{fig:cues}
\end{figure}

If no reader profile accounts for the failure, the explanations themselves may. Of the 2,572 judgments, 2,478 included a non-empty explanation. Among explanations of artificial threads, the most frequently cited cues were the manner of expression (234 explanations), a natural feel (208), spelling errors or missing accents (195), intuition (192), resemblance to real social media (182), and informal language (179). Yet the informative pattern is not which cues readers mention but where each cue leads them. Figure~\ref{fig:cues} restricts attention to judgments of \emph{artificial} threads and plots, for each concrete cue family, the share of ``human'' verdicts among explanations citing that cue.

The cue families divide cleanly (Figure~\ref{fig:cues}). Among judgments of artificial threads, explanations citing informal language, emotion or sarcasm, insults, or spelling errors concluded "human" between 73\% and 88\% of the time, above the 65.4\% base rate, whereas explanations citing machine signatures (excessive polish, repetition, over-explanation, or generic, soulless writing) did so only between 14\% and 25\% of the time. Machine signatures were also cited less often, for example, repetition appeared in 79 explanations of artificial threads, against 179 for informal language and 195 for spelling errors.

These associations concern what readers said, not what the threads contained. To test whether the two are connected, we measured the density of humanizer-style informal markers in the messages each participant actually saw. The rates were 3.3 markers per 100 words in artificial threads (range 0.4--8.7) and 0.4 in authentic threads (range 0--2.1). Among judgments of artificial threads, denser informality did not make readers more likely to cite it. Overall, 22.4\% of explanations of artificial threads mentioned informality, spelling, or accents (21.0\% for authentic threads), and density did not predict doing so (OR \(=1.10\) per additional marker per 100 words, 95\% CI [0.90, 1.34]), and across terciles of density, the share was 23\%, 18\%, and 26\%. Nor did density predict the verdict. In a model of ``human'' judgments including density, provenance, and their interaction, the slope was flat for both artificial threads (OR \(=0.94\), 95\% CI [0.83, 1.05]) and authentic threads (OR \(=1.02\), 95\% CI [0.69, 1.52]), with no interaction (OR \(=0.92\), 95\% CI [0.62, 1.36]). When each thread was left out in turn, the artificial-thread slope reached significance only once and the interaction never did. Informality thus works as a generic cue that readers invoke to justify a ``human'' verdict, not as a response to how informal a given thread actually is. Because informality barely varies across authentic threads, however, the estimate for authentic threads cannot rule out moderate effects.

\subsection{Do incivility and disagreement buy realism?}
\label{sec:incivility-realism}

Perhaps the threads pass only because they are saturated with uncivil jargon. We test this directly. Re-coding every displayed message with the platform's classifier prompt (Section~\ref{sec:measures}) reproduces the runtime composition well (45.7\% of artificial messages flagged, against 48\% during generation) and shows authentic threads to be uncivil too (37.1\%). Relating each thread's realized incivility to readers' verdicts, however, gives the opposite of what the abovementioned assumption predicts. Among artificial threads, each additional 10 percentage points of uncivil messages lowered the odds of a ``human'' verdict (OR \(=0.79\), 95\% CI [0.63, 0.98], \(p=.03\)), even as it raised them among authentic threads (OR \(=1.14\), 95\% CI [1.04, 1.24], \(p=.003\)). The provenance-by-incivility interaction (OR \(=0.69\), 95\% CI [0.55, 0.88], \(p=.002\)) held when any single thread was removed (OR between 0.66 and 0.75, largest \(p=.024\)), and the per-thread correlations ran the same way ($\rho = 0.49$ authentic, $-0.38$ artificial). Among artificial threads, more incivility made detection more likely, not less. Every artificial thread targeted the same 50\% level, this does not show that incivility as such hurts the simulation, only that, within the range we produced, more of it did not help. Because realized incivility in the artificial threads spanned only 25--62.5\%, these data cannot identify a threshold beyond which incivility begins to read as fake. Whether such a tipping point exists requires manipulating incivility across a wider range. Informality behaved differently, as marker density did not predict verdicts for either source (Section~\ref{sec:cues}).

Disagreement was not manipulated in the Turing test since every artificial thread targeted an even split of agents for and against the article. That target fixed the balance of stances toward the article, not how often replies contested the message they answered. Realized shares still varied across threads, as they did in authentic ones. We therefore related this observed variation to verdicts, as we did for incivility, and found no comparable pattern. Among replies, 79\% of artificial and 65\% of authentic messages disagreed with the message they answered (190 and 156 of 240). Artificial messages almost always took a side: 6\% were neutral toward the issue, against 39\% of authentic messages (15 and 101 of 256). Like-minded and opposing messages were balanced in aggregate in artificial threads (125 versus 116), but not within each thread (31--64\% like-minded among messages taking a side). Neither the share of disagreeing replies nor the like-minded share predicted a ``human'' verdict, in either provenance (disagreement: artificial OR \(=0.99\) per 10 percentage points, 95\% CI [0.90, 1.08], authentic OR \(=0.92\), 95\% CI [0.84, 1.01], and like-minded share: artificial OR \(=1.03\), 95\% CI [0.88, 1.21], authentic OR \(=1.03\), 95\% CI [0.96, 1.11]). Because variation in artificial threads was constrained by design, these null results do not rule out that larger differences in disagreement would affect perceived realism.\footnote{Among artificial threads, those that departed further from an even split of views were judged human somewhat more often (OR \(=1.36\) per 10 percentage points, \(p=.02\)), but this association did not differ significantly from that in authentic threads (\(p=.12\)).} Artificial threads also asked few questions: 2\% of their messages contained one, against 21\% of authentic messages (5 and 53 of 256).

These findings are observational associations within each provenance. Incivility was not manipulated inside the Turing test, and artificial threads vary over a restricted, generally high range. The analysis can therefore rule out the ``hostility did it'' account, since more hostility hurts rather than helps, without identifying what positively drives passing.

A secondary task confirmed that the platform's incivility setting is perceptible and that the level used in the Turing test is a realistic one (Appendix~\ref{sec:incivility-task}). Participants ranked the three discussions in the intended order of incivility, and they placed their own online circles, on average, at the 50\% level used throughout the Turing test, while associating higher incivility with social media in general.

\FloatBarrier
\section{Discussion and conclusion}
\label{sec:discussion}

Simulated political discussions have so far been easy to spot because they were polite, formal, and too agreeable \citep{bouleimen2026}. Following the directions that \citet{bouleimen2026} proposed, we built a multi-agent system whose agents disagree, are at times uncivil, and write informally, and we tested it, to our knowledge for the first time, in a language other than English. Three findings stand out.

First, readers could not tell our simulated discussions from authentic ones. Both were judged human about two times out of three (65\% versus 66\%), accuracy was no better than a coin flip, and the difference is small enough to rule out gaps of the size earlier work detected. Second, this failure was shared. It did not depend on thread length or topic, and no group of readers, defined by age, use of generative AI, or use of text-based platforms, did reliably better. Third, what readers said guided their judgments was not what actually shaped them. They justified ``human'' verdicts by pointing to informal writing, spelling errors, and insults, yet the amount of informality in a thread neither changed their explanations nor their verdicts, variation in disagreement across threads made no difference, and incivility made authentic threads seem more human while giving artificial ones away. These findings offer little support for our expectation that disagreement, incivility, and informality would make simulated discussions more convincing. The system passed as a whole. Within threads, however, none of these features, as they varied across conversations, made a thread more likely to be judged human.

These findings have three implications. First, passing a collective Turing test shows only that readers cannot distinguish simulated discussions from authentic ones, not that the simulations reproduce the structure or content of real discussions. Our simulated discussions were far more informal than real ones, contained almost no neutral voices (6\% of messages, against 39\% in authentic threads), and rarely asked questions, yet they passed. Simulations used as stand-ins for real discussion therefore need validation beyond attribution rates. Second, readers' heuristics for spotting machine writing are not only flawed \citep{jakesch2023,jones2025} but loosely connected to the text itself. The cues people report appear to function less as observations than as post-hoc justifications. The amount of each cue present in a thread did not predict verdicts. Researchers should not infer what drives detection from what participants say, and advice that teaches people to spot synthetic content by its typos or polish is likely misleading. Third, whether incivility signals a human author depends on who produced it. \citet{paik2026} found that incivility raised humanness ratings for single posts. In our threads it did so only for authentic ones. Authentic incivility often took the form of sarcasm tied to what others had just said, whereas the agents' incivility was more explicit and, we suspect, more formulaic.

Four limitations qualify these conclusions. Whether humanizing simulated discussions pays off cannot be settled by the present design, which tested the complete system without a non-humanized control. Two observations bear on this limitation. Earlier research identified non-humanized multi-party discussions as artificial 61\% of the time \citep{bouleimen2026}, whereas ours were judged human as often as authentic ones, which is consistent with the full package helping, although language, models, and design differ between the studies. Within our threads, however, more informality did not help and more incivility hurt. Some roughening may be needed to move simulated discussions out of the polished register that gave earlier ones away, but beyond that point, adding more does not buy realism. The corpus covers one language, two topics, and 16 artificial conversations, so results could depend on the particular conversations sampled. By treating conversations as a source of random variation, and by resampling respondents and conversations jointly in the bootstrap, the models reduce this sensitivity; the main result also holds when any single conversation is removed. Even so, 16 conversations per source are a narrow base for generalizing to Spanish political discussion at large. Participants read finished discussions rather than taking part in them, so the test measures collective attribution, not the interactive test \citet{turing1950} described. Whether simulated discussions would hold up once readers could question or provoke the agents remains an open question. Finally, the analyses relating incivility, disagreement, and informality to verdicts are observational, and disagreement, in particular, was held constant by design, so its causal role in perceived realism remains to be tested by manipulating it directly.

Our findings point to what future work should do to make simulated discussions more realistic. Informality should be calibrated to the levels found in real discussion rather than maximized, since more of it did not help. Incivility should be grounded in the preceding messages of the thread, including the sarcasm and irony the system did not script. Simulations should include agents who are undecided, curious, or seeking information. This user type appears frequently in the authentic Reddit threads yet was nearly absent from our simulated ones. Factorial designs that switch each component on and off can then show which ones matter, and validation should compare simulated and real discussions on their full distribution of features and on how agents respond to persuasion and moderation.

\section*{Ethical considerations}
This study deliberately generated uncivil and, at times, hateful political speech. All synthetic content was produced offline and shown only to consenting, compensated respondents informed that they were evaluating conversations for a research study. The stimuli will be published as static, anonymized threads, and authentic Reddit threads were anonymized by replacing usernames with common given names and removing user metadata. Respondents were exposed to levels of hostility comparable to those they reported encountering in their own online circles (Appendix~\ref{sec:incivility-task}). The study was conducted within the CSSINFOYOUTH project, whose research protocol was approved by the Ethics Committee of the Universitat de Barcelona.

\section*{Data and code availability}

The conversation stimuli and the simulation platform will be made publicly available upon publication.
De-identified participant-level data and analysis code can be made available under the conditions of the ethics approval and panel agreements.

\section*{Competing interests}

The authors declare no competing interests.

\section*{Funding}

This work was supported by the project CSSINFOYOUTH (``Uncovering political information diets among youth through novel computational methods''), funded by the ``la Caixa'' Foundation under the Social Research call, and by a UKRI Future Leaders Fellowship (award number UKRI2362; PI: Andreu Casas). Paula Szewach acknowledges the AI4S fellowship within the ``Generación D'' initiative by Red.es, Ministerio para la Transformación Digital y de la Función Pública, for talent attraction (C005/24-ED CV1), funded by NextGenerationEU through the PRTR. The views expressed are those of the authors only and do not necessarily reflect those of the European Union or the funding agencies.

\section*{Author contributions}

Alejandro de la Fuente Cuesta, Martín García Ortiz, and Alex Casadevall Bover contributed equally to this work.
Alejandro de la Fuente Cuesta contributed to the conceptualization of the study, developed the simulation platform, coordinated with the survey companies (Netquest and Prolific), collected the data, conducted the analyses, and wrote and revised the manuscript.
Martín García Ortiz and Alex Casadevall Bover contributed to the conceptualization of the study, developed the simulation platform, coordinated with the survey companies (Netquest and Prolific), collected the data, conducted the analyses, and revised the manuscript.
Laia Castro Herrero contributed to the conceptualization of the study, data collection, and survey design, and wrote and revised the manuscript.
Rupert Kiddle contributed to the development of the simulation platform and revised the manuscript.
Paula Szewach designed the survey, coordinated the license for the survey platform (Qualtrics), coordinated with the survey companies (Netquest and Prolific), assisted with data collection, and revised the manuscript. Itzá Camacho-de Domingo designed the survey, assisted with data collection, and revised the manuscript.
Andreu Casas contributed to the conceptualization of the study and data collection, and revised the manuscript.
All authors approved the final version of the manuscript.

\section*{Use of generative AI}

The authors used generative AI tools to assist with writing code for the simulation platform and the analyses, and to improve the clarity of the English in the manuscript. Separately from this assistance, large language models are part of the study's method: they generate the agents' messages and code participants' open-ended explanations, as described in the Methods and Appendices~\ref{app:models} and~\ref{app:llmcoding}. The authors reviewed and verified all AI-assisted code and text and take full responsibility for the content of this article.

\begingroup
\small
\setlength{\bibsep}{1pt}
\bibliographystyle{plainnat}
\bibliography{main}

\begin{thebibliography}{27}
\providecommand{\natexlab}[1]{#1}
\providecommand{\url}[1]{\texttt{#1}}
\expandafter\ifx\csname urlstyle\endcsname\relax
  \providecommand{\doi}[1]{doi: #1}\else
  \providecommand{\doi}{doi: \begingroup \urlstyle{rm}\Url}\fi

\bibitem[Bail(2024)]{bail2024}
Christopher~A. Bail.
\newblock Can generative {AI} improve social science?
\newblock \emph{Proceedings of the National Academy of Sciences}, 121\penalty0
  (21):\penalty0 e2314021121, 2024.
\newblock \doi{10.1073/pnas.2314021121}.

\bibitem[Bouleimen et~al.(2026)Bouleimen, De~Marzo, Kim, Pagan, Metzler,
  Giordano, Hann{\'a}k, and Garcia]{bouleimen2026}
Azza Bouleimen, Giordano De~Marzo, Taehee Kim, Nicol{\`o} Pagan, Hannah
  Metzler, Silvia Giordano, Anik{\'o} Hann{\'a}k, and David Garcia.
\newblock The collective turing test: Large language models can generate
  realistic multi-user discussions.
\newblock \emph{Scientific Reports}, 2026.
\newblock \doi{10.1038/s41598-026-62286-9}.
\newblock URL \url{https://www.nature.com/articles/s41598-026-62286-9}.

\bibitem[Cameron et~al.(2011)Cameron, Gelbach, and Miller]{cameron2011}
A.~Colin Cameron, Jonah~B. Gelbach, and Douglas~L. Miller.
\newblock Robust inference with multiway clustering.
\newblock \emph{Journal of Business \& Economic Statistics}, 29\penalty0
  (2):\penalty0 238--249, 2011.
\newblock \doi{10.1198/jbes.2010.07136}.

\bibitem[Coe et~al.(2014)Coe, Kenski, and Rains]{coe2014}
Kevin Coe, Kate Kenski, and Stephen~A. Rains.
\newblock Online and uncivil? patterns and determinants of incivility in
  newspaper website comments.
\newblock \emph{Journal of Communication}, 64\penalty0 (4):\penalty0 658--679,
  2014.
\newblock \doi{10.1111/jcom.12104}.

\bibitem[{Gemma Team}(2026)]{gemma4report}
{Gemma Team}.
\newblock Gemma 4 technical report, 2026.
\newblock URL \url{https://arxiv.org/abs/2607.02770}.

\bibitem[Grossmann et~al.(2023)Grossmann, Feinberg, Parker, Christakis,
  Tetlock, and Cunningham]{grossmann2023}
Igor Grossmann, Matthew Feinberg, Dawn~C. Parker, Nicholas~A. Christakis,
  Philip~E. Tetlock, and William~A. Cunningham.
\newblock {AI} and the transformation of social science research.
\newblock \emph{Science}, 380\penalty0 (6650):\penalty0 1108--1109, 2023.
\newblock \doi{10.1126/science.adi1778}.

\bibitem[Jakesch et~al.(2023)Jakesch, Hancock, and Naaman]{jakesch2023}
Maurice Jakesch, Jeffrey~T. Hancock, and Mor Naaman.
\newblock Human heuristics for {AI}-generated language are flawed.
\newblock \emph{Proceedings of the National Academy of Sciences}, 120\penalty0
  (11):\penalty0 e2208839120, 2023.
\newblock \doi{10.1073/pnas.2208839120}.

\bibitem[Jannai et~al.(2023)Jannai, Meron, Lenz, Levine, and
  Shoham]{jannai2023}
Daniel Jannai, Amos Meron, Barak Lenz, Yoav Levine, and Yoav Shoham.
\newblock Human or not? a gamified approach to the turing test, 2023.
\newblock URL \url{https://arxiv.org/abs/2305.20010}.

\bibitem[Jones and Bergen(2024)]{jones2024}
Cameron~R. Jones and Benjamin~K. Bergen.
\newblock Does {GPT}-4 pass the {T}uring test?
\newblock In \emph{Proceedings of the 2024 Conference of the North American
  Chapter of the Association for Computational Linguistics: Human Language
  Technologies}, pages 5183--5210. Association for Computational Linguistics,
  2024.
\newblock \doi{10.18653/v1/2024.naacl-long.290}.
\newblock URL \url{https://aclanthology.org/2024.naacl-long.290/}.

\bibitem[Jones and Bergen(2026)]{jones2026}
Cameron~R. Jones and Benjamin~K. Bergen.
\newblock Large language models pass a standard three-party turing test.
\newblock \emph{Proceedings of the National Academy of Sciences}, 123\penalty0
  (21):\penalty0 e2524472123, 2026.
\newblock \doi{10.1073/pnas.2524472123}.

\bibitem[Jones et~al.(2025)Jones, Rathi, Taylor, and Bergen]{jones2025}
Cameron~R. Jones, Ishika Rathi, Sydney Taylor, and Benjamin~K. Bergen.
\newblock People cannot distinguish {GPT}-4 from a human in a turing test.
\newblock In \emph{Proceedings of the 2025 ACM Conference on Fairness,
  Accountability, and Transparency}, pages 1574--1598. Association for
  Computing Machinery, 2025.
\newblock \doi{10.1145/3715275.3732108}.

\bibitem[Lakens(2017)]{lakens2017}
Dani{\"e}l Lakens.
\newblock Equivalence tests: A practical primer for t tests, correlations, and
  meta-analyses.
\newblock \emph{Social Psychological and Personality Science}, 8\penalty0
  (4):\penalty0 355--362, 2017.
\newblock \doi{10.1177/1948550617697177}.

\bibitem[Larooij and T{\"o}rnberg(2025)]{larooij2025}
Maik Larooij and Petter T{\"o}rnberg.
\newblock Can we fix social media? testing prosocial interventions using
  generative social simulation, 2025.

\bibitem[{llmfan46}(2026)]{gemmaHereticModel}
{llmfan46}.
\newblock gemma-4-31b-it-uncensored-heretic.
\newblock
  \url{https://huggingface.co/llmfan46/gemma-4-31B-it-uncensored-heretic},
  2026.
\newblock Model card, accessed 29 July 2026.

\bibitem[Lu and Liang(2024)]{lu2024}
Shuning Lu and Hai Liang.
\newblock Silencing online incivility: Examining the effects of impoliteness
  and intolerance in online political discussions.
\newblock \emph{Journal of Broadcasting \& Electronic Media}, 68\penalty0
  (4):\penalty0 538--559, 2024.
\newblock \doi{10.1080/08838151.2024.2360596}.

\bibitem[Mili{\v{c}}ka et~al.(2025)Mili{\v{c}}ka, Marklov{\'a}, Drobil, and
  Posp{\'i}{\v{s}}ilov{\'a}]{milicka2025}
Ji{\v{r}}{\'i} Mili{\v{c}}ka, Anna Marklov{\'a}, Ond{\v{r}}ej Drobil, and Eva
  Posp{\'i}{\v{s}}ilov{\'a}.
\newblock Learning to detect {AI} texts and learning the limits.
\newblock \emph{PLOS ONE}, 20\penalty0 (10):\penalty0 e0333007, 2025.
\newblock \doi{10.1371/journal.pone.0333007}.

\bibitem[Paik et~al.(2026)Paik, Ventura, Ansell, Bode, Toney-Wails, and
  Singh]{paik2026}
Sejin Paik, Tiago Ventura, Rebecca Ansell, Leticia Bode, Autumn Toney-Wails,
  and Lisa Singh.
\newblock Humans show limited ability to distinguish human-authored from
  {AI}-generated political content on social media.
\newblock \emph{Proceedings of the National Academy of Sciences}, 123\penalty0
  (48):\penalty0 e2534309123, 2026.
\newblock \doi{10.1073/pnas.2534309123}.

\bibitem[Park et~al.(2023)Park, O'Brien, Cai, Morris, Liang, and
  Bernstein]{park2023}
Joon~Sung Park, Joseph O'Brien, Carrie~Jun Cai, Meredith~Ringel Morris, Percy
  Liang, and Michael~S. Bernstein.
\newblock Generative agents: Interactive simulacra of human behavior.
\newblock In \emph{Proceedings of the 36th Annual ACM Symposium on User
  Interface Software and Technology}, pages 1--22. Association for Computing
  Machinery, 2023.
\newblock \doi{10.1145/3586183.3606763}.

\bibitem[Radivojevic et~al.(2024)Radivojevic, Chou, Badillo-Urquiola, and
  Brenner]{radivojevic2024}
Kristina Radivojevic, Matthew Chou, Karla Badillo-Urquiola, and Paul Brenner.
\newblock Human perception of {LLM}-generated text content in social media
  environments, 2024.
\newblock URL \url{https://arxiv.org/abs/2409.06653}.

\bibitem[Rega et~al.(2023)Rega, Marchetti, and Stanziano]{rega2023}
Rossella Rega, Rita Marchetti, and Anna Stanziano.
\newblock Incivility in online discussion: An examination of impolite and
  intolerant comments.
\newblock \emph{Social Media + Society}, 9\penalty0 (2), 2023.
\newblock \doi{10.1177/20563051231180638}.

\bibitem[Rossetti et~al.(2024)Rossetti, Stella, Cazabet, Abramski, Cau,
  Citraro, Failla, Improta, Morini, and Pansanella]{rossetti2024}
Giulio Rossetti, Massimo Stella, R{\'e}my Cazabet, Katherine Abramski, Erica
  Cau, Salvatore Citraro, Andrea Failla, Riccardo Improta, Virginia Morini, and
  Valentina Pansanella.
\newblock Y social: an {LLM}-powered social media digital twin, 2024.

\bibitem[Stanislaw and Todorov(1999)]{stanislaw1999}
Harold Stanislaw and Natasha Todorov.
\newblock Calculation of signal detection theory measures.
\newblock \emph{Behavior Research Methods, Instruments, \& Computers},
  31\penalty0 (1):\penalty0 137--149, 1999.
\newblock \doi{10.3758/BF03207704}.

\bibitem[T{\"o}rnberg et~al.(2023)T{\"o}rnberg, Valeeva, Uitermark, and
  Bail]{tornberg2023}
Petter T{\"o}rnberg, Diliara Valeeva, Justus Uitermark, and Christopher Bail.
\newblock Simulating social media using large language models to evaluate
  alternative news feed algorithms, 2023.

\bibitem[Turing(1950)]{turing1950}
Alan~M. Turing.
\newblock Computing machinery and intelligence.
\newblock \emph{Mind}, LIX\penalty0 (236):\penalty0 433--460, 1950.
\newblock \doi{10.1093/mind/LIX.236.433}.

\bibitem[Van't~Riet and Van~Stekelenburg(2022)]{vantriet2022}
Jonathan Van't~Riet and Aart Van~Stekelenburg.
\newblock The effects of political incivility on political trust and political
  participation: A meta-analysis of experimental research.
\newblock \emph{Human Communication Research}, 48\penalty0 (2):\penalty0
  203--229, 2022.
\newblock \doi{10.1093/hcr/hqab022}.

\bibitem[Weidmann(2025)]{heretic2025}
Philipp~Emanuel Weidmann.
\newblock Heretic: Fully automatic censorship removal for language models.
\newblock \url{https://github.com/p-e-w/heretic}, 2025.
\newblock Software repository, accessed 29 July 2026.

\bibitem[Zhou et~al.(2024)Zhou, He, and Sun]{zhou2024}
Ying Zhou, Ben He, and Le~Sun.
\newblock Humanizing machine-generated content: Evading {AI}-text detection
  through adversarial attack.
\newblock In \emph{Proceedings of the 2024 Joint International Conference on
  Computational Linguistics, Language Resources and Evaluation}, pages
  8427--8437. ELRA Language Resource Association, 2024.
\newblock URL \url{https://aclanthology.org/2024.lrec-main.739/}.

\end{thebibliography}
\endgroup

\appendix

\section{Models and generation settings}
\label{app:models}

Table~\ref{tab:models} lists the model and settings used for each role in the pipeline. The Performer model, \nolinkurl{llmfan46/gemma-4-31B-it-uncensored-heretic}, is derived from the dense, 30.7-billion-parameter instruction-tuned Gemma~4 model \citep{gemma4report}. It was produced with Heretic v1.2.0, which applies directional ablation to reduce refusals while limiting divergence from the base model \citep{heretic2025}. It was served on a high-performance computing cluster. Each session used 8 agents and ran until at least 16 usable messages had been obtained, and sessions that produced more were truncated to the first 16 without editing.

\begin{table}[H]
\centering
\caption{Models and generation settings by pipeline role}
\label{tab:models}
\small
\begin{tabularx}{\linewidth}{@{}>{\raggedright\arraybackslash}p{0.25\linewidth}>{\raggedright\arraybackslash}p{0.34\linewidth}>{\raggedright\arraybackslash}X@{}}
\toprule
Role & Model & Settings \\
\midrule
Performer (writes messages) & gemma-4-31B-it-uncensored-heretic & temperature 1.4, top-$p$ .8, max.\ 384 tokens, 3-message memory \\
Director (orchestrates) & Claude Sonnet 4.6 & temperature .8, top-$p$ .8, max.\ 1,024 tokens \\
Moderator (extracts message) & Claude Haiku 4.5 & -- \\
Classifier (labels messages) & Claude Haiku 4.5  & -- \\
\bottomrule
\end{tabularx}
\end{table}

\section{Additional results}
\label{app:results}

\begin{table}[H]
\centering
\caption{Human attribution and classification accuracy}
\label{tab:outcomes}
\begin{tabular}{lrrr}
\toprule
Outcome & \(n\) & Estimate (\%) & 95\% CI (\%)\\
\midrule
Overall accuracy & 2,572 & 50.4 & 48.5--52.3\\
Artificial detected as AI & 1,286 & 34.6 & 32.1--37.2\\
Artificial judged human & 1,286 & 65.4 & 62.8--67.9\\
Authentic judged human & 1,286 & 66.2 & 63.5--68.7\\
\midrule
Accuracy, 8 messages & 1,286 & 49.2 & 46.5--52.0\\
Accuracy, 16 messages & 1,286 & 51.6 & 48.8--54.3\\
\bottomrule
\end{tabular}
\begin{minipage}{0.92\linewidth}
\footnotesize \emph{Note.} Intervals in the table are Wilson intervals for proportions. Chance inference and the provenance difference account for repeated observations as described in the text.
\end{minipage}
\end{table}

\section{Robustness checks}
\label{app:robust}

\begin{figure}[H]
\centering
\includegraphics[width=0.7\linewidth]{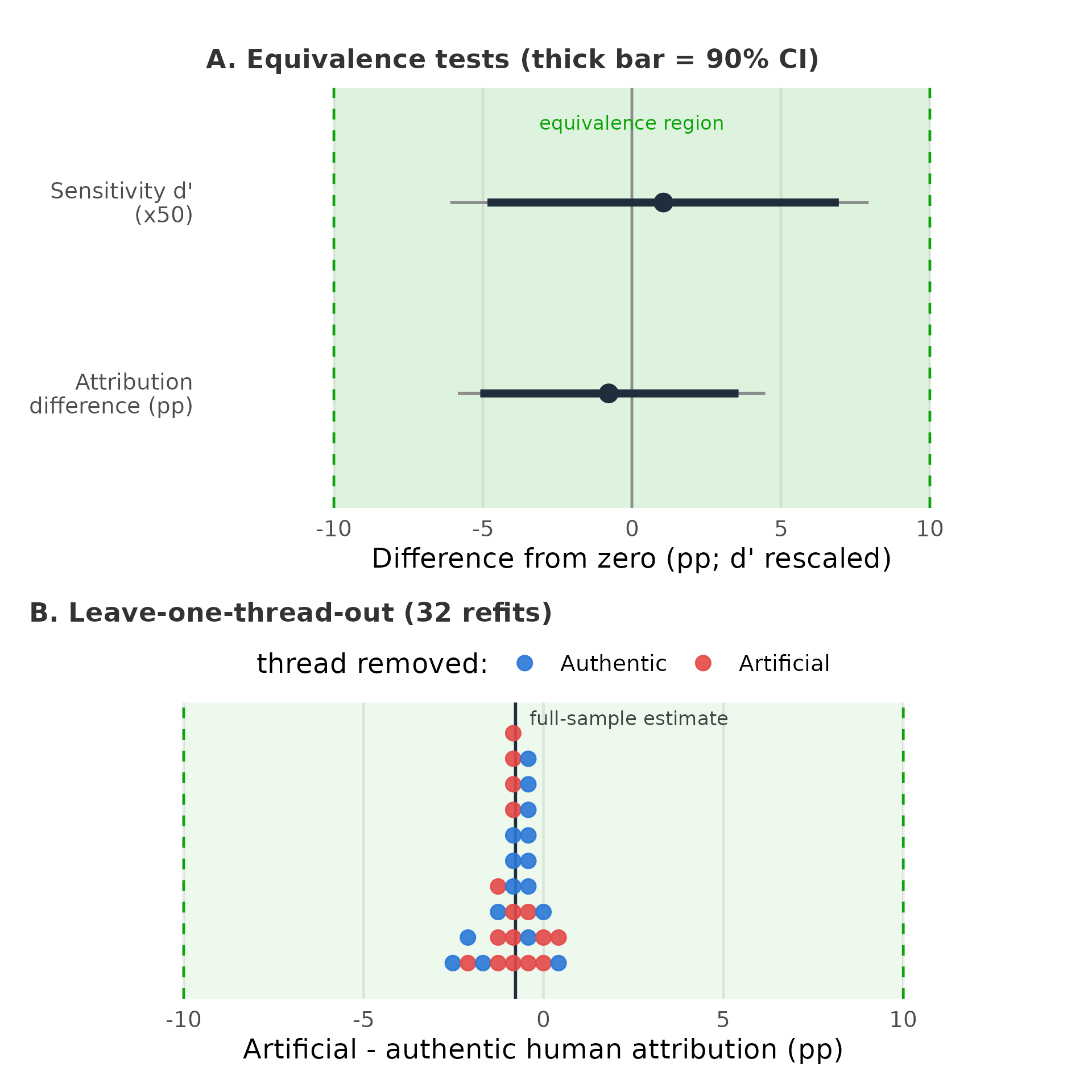}
\caption{Equivalence tests and leave-one-thread-out refits.
(A) Two one-sided tests: points are observed values, thin bars 95\% and thick bars 90\% two-way bootstrap intervals, and the shaded band the pre-specified equivalence region (\(\pm10\) points for attribution and \(\pm0.20\) for \(d'\), rescaled by 50 to share the axis).
Equivalence requires the 90\% interval to fall inside the band, which it does for both quantities.
(B) Leave-one-thread-out refits of the attribution difference, one dot per refit stacked where estimates coincide, colored by the provenance of the removed thread. The vertical line is the full-sample estimate and the shaded band the equivalence region.}
\label{fig:robust}
\end{figure}

To check that a few unusually convincing conversations do not drive the result, we refit both central quantities with each of the 32 threads removed in turn. Removing any single thread moves the attribution difference only between \(-2.4\) and \(+0.6\) points, and \(d'\) between \(-0.02\) and \(0.07\), and no single conversation pushes either quantity outside the equivalence margin (Figure~\ref{fig:robust}B). The result is a property of the stimulus set as a whole rather than of a few items.

\section{Individual differences}
\label{app:indiv}

A linear model can miss non-linearities and interactions. Perhaps only young, heavy AI users who also read slowly perform well. To test this possibility, we fit a random forest (2,000 trees) predicting each respondent's accuracy from all fourteen person-level variables, and compared its performance against a permutation null obtained by shuffling the outcome. The forest does extract a signal, but a vanishingly small one: out-of-bag \(R^2=0.009\), above the permuted null (\(p=.005\)) yet accounting for under 1\% of the variance in accuracy. Its out-of-bag predictions span only 43.5\% to 58.2\% between the 10th and 90th percentiles. The variables carrying that thin signal are process measures, such as median time per item and total duration, rather than any stable trait. All demographic and media-use variables register near-zero importance. The honest summary is therefore not that individual differences are exactly zero, but that they are negligible: with fourteen candidate predictors and a flexible learner, respondent characteristics explain very little of who detects an artificial thread, although with only four judgments per respondent, individual accuracy is measured with considerable noise. Detection failure in this task is a property of the stimuli and of broadly shared judgment heuristics, rather than of any identifiable subgroup of unusually credulous readers.

\begin{figure}[H]
\centering
\includegraphics[width=\linewidth]{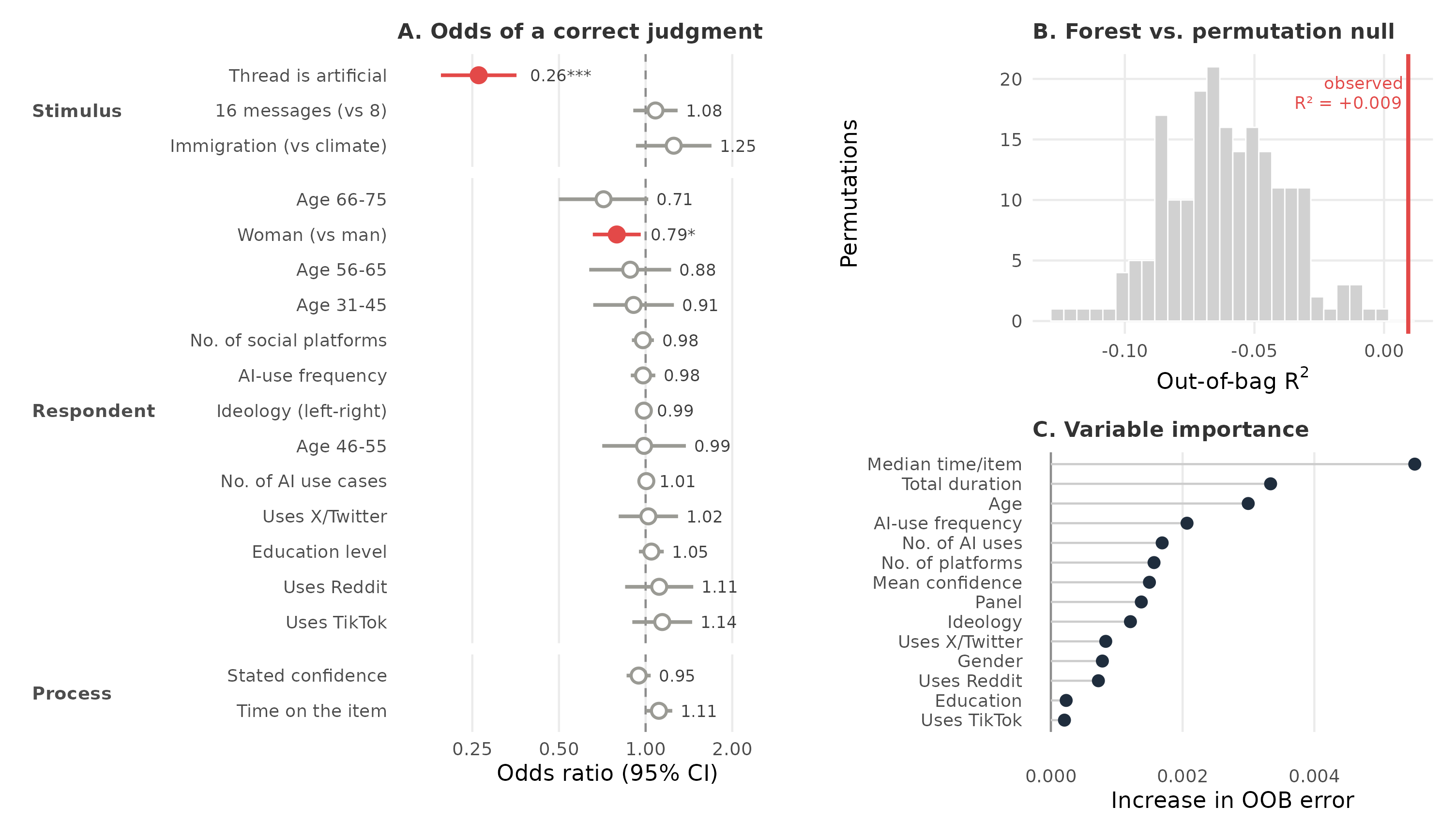}
\caption{No respondent profile predicts detection.
(A) Odds of a correct judgment from a logistic mixed model with crossed random intercepts for respondent and thread. Filled points are significant at \(p<.05\).
Thirteen coefficients for respondent characteristics are tested, and the single nominal hit does not survive multiplicity correction. The large coefficient for artificial threads reflects the overall bias toward answering ``human'' rather than detection.
(B) Out-of-bag \(R^2\) of a random forest predicting respondent-level accuracy from all fourteen person-level variables (red line), against the distribution obtained when the outcome is permuted (grey).
The forest beats the null but explains under 1\% of the variance.
(C) Permutation importance for each predictor. The largest contributions come from response-process measures rather than demography or media use.}
\label{fig:indiv}
\end{figure}

\section{Secondary incivility task}
\label{sec:incivility-task}

\begin{figure}[H]
\centering
\includegraphics[width=\linewidth]{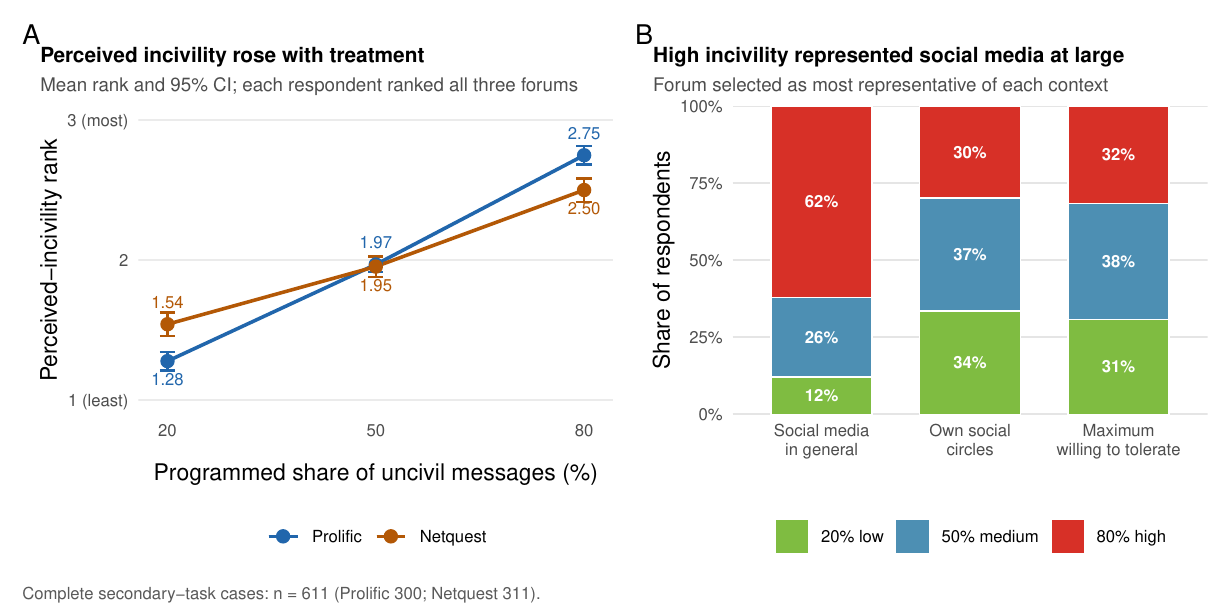}
\caption{Secondary incivility task. (A) Mean perceived-incivility rank by programmed and realized share of uncivil messages, separately by sample. Bars are 95\% confidence intervals. (B) Programmed discussion selected as representative of each online context.}
\label{fig:incivility}
\end{figure}

Participants clearly perceived the programmed incivility gradient (Figure~\ref{fig:incivility}). Mean ranks were 1.41, 1.96, and 2.62 for the 20\%, 50\%, and 80\% discussions, respectively (Friedman \(\chi^2(2)=448.21\), \(p<.001\)), and 59.9\% of participants placed all three discussions in the intended order. Across both panels, the gradient was monotonic. It was, however, steeper in Prolific than in Netquest.

The high-incivility discussion was selected as representative of social media in general by 62.0\% of respondents, compared with 29.8\% for their own circles and 31.6\% as their maximum tolerable level. Hence, respondents placed the broader social media environment substantially closer to the high-incivility condition, while locating both their immediate online circles and their tolerance threshold near the midpoint of the scale. The general-versus-own-circles difference was 16.1 points (95\% CI [13.7, 18.5], \(p<.001\)), whereas own circles and maximum tolerance did not differ (difference \(=-1.4\), 95\% CI \([-3.9,1.1]\), \(p=.283\)). The 50\% incivility level used in the Turing test therefore aligned closely with the average level respondents associated with their immediate online environments, even as they perceived the wider platform as considerably more uncivil.

\section{LLM coding of open-ended explanations}
\label{app:llmcoding}

Explanations were coded in batches of 15 with a Gemma~4 model at temperature 0. The model received only the text of each explanation, not the participant's verdict or the provenance of the thread. Categories 1--8 correspond to the cue families identified in an initial inspection of a random sample of explanations. Categories 9--14 were added after a topic model of the explanations revealed recurring reasons that the first eight did not capture. With the full codebook, 1.2\% of explanations remained uncoded. The system prompt and the user prompt sent with each batch were as follows.

\paragraph{System prompt.}
\begin{quote}\small\ttfamily\raggedright
You are coding open-ended explanations written by Spanish-speaking survey participants who had just judged whether an online political discussion was written by humans or generated by AI.

For each explanation, return:\\
\hspace*{1em}- \textquotedbl{}codes\textquotedbl{}: every applicable category id (multi-label; use [] if nothing applies)\\
\hspace*{1em}- \textquotedbl{}direction\textquotedbl{}: \textquotedbl{}human\textquotedbl{} if the cited evidence argues the thread is human-written, \textquotedbl{}ai\textquotedbl{} if it argues the thread is AI-generated, \textquotedbl{}mixed\textquotedbl{} if both, \textquotedbl{}none\textquotedbl{} if the text gives no evidential direction\\
\hspace*{1em}- \textquotedbl{}specificity\textquotedbl{}: \textquotedbl{}concrete\textquotedbl{} if the explanation points at specific textual features or quotes the thread, \textquotedbl{}global\textquotedbl{} if it reports only an overall impression\\
\hspace*{1em}- \textquotedbl{}hostility\_reading\textquotedbl{}: if the explanation mentions insults, aggression, hostility, contempt or a heated tone: \textquotedbl{}human\textquotedbl{} if it treats them as a sign of human authorship (e.g. 'la gente insulta así'), \textquotedbl{}ai\textquotedbl{} if it treats them as a sign of AI (e.g. forced, exaggerated, gratuitous or staged hostility), \textquotedbl{}mixed\textquotedbl{} if both; \textquotedbl{}none\textquotedbl{} if hostility is not mentioned\\
\hspace*{1em}- \textquotedbl{}informality\_reading\textquotedbl{}: the same for informal register, slang, abbreviations, spelling errors or missing accents: \textquotedbl{}human\textquotedbl{}, \textquotedbl{}ai\textquotedbl{}, \textquotedbl{}mixed\textquotedbl{} or \textquotedbl{}none\textquotedbl{}

Code what the explanation actually says, not whether it is correct. Be conservative: do not assign a category on a loose association. Reply with JSON only.
\end{quote}

\paragraph{User prompt (each batch).}
\begin{quote}\small\ttfamily\raggedright
Categories:\\
1. informal\_register: Informal or colloquial writing: slang, abbreviations (q, pa, xq), everyday street register, non-standard vocabulary.\\
2. spelling\_errors: Spelling mistakes, missing accents, faulty punctuation, typos, careless syntax.\\
3. insults\_aggression: Insults, vulgarity, hostility, aggressive or contemptuous tone.\\
4. emotion\_sarcasm: Emotional heat, sarcasm, irony, humour, personal feeling.\\
5. too\_polished: Writing judged too correct, too formal, too well written, or too long for the setting ('demasiado' formulations).\\
6. repetition\_uniformity: Repetition, uniform style across speakers, symmetrical or templated structure, mechanical turn-taking.\\
7. over\_explained: Over-argued or over-explained: too many data points, too much reasoning, essay-like contributions.\\
8. generic\_soulless: Generic, shallow, empty, 'sin alma', lacking substance or stakes.\\
9. manner\_of\_expression: The way of phrasing itself: turns of speech, idiom, 'la forma de expresarse', wording that feels crafted or uncrafted. Use when the reason is about phrasing but NOT about register (1) or errors (2).\\
10. ecological\_typicality: The thread resembles (or fails to resemble) what the reader actually sees on social media: 'esto se ve constantemente en RRSS', typical or atypical of real platform discussion.\\
11. conversational\_dynamics: Interaction structure: who replies to whom, escalation, topic drift, message length or rhythm, participants talking past each other.\\
12. content\_stance: Judgement based on the political content or opinions expressed (e.g. 'son comentarios racistas', the arguments themselves), rather than on how they are written.\\
13. timing\_metadata: Timestamps, reply speed, implausible message timing, likes.\\
14. ai\_capability\_belief: Explicit beliefs about what AI can or cannot do ('la IA aún no consigue esto', 'las IA no insultan').\\
15. intuition\_unarticulated: No articulable reason: hunch, impression, uncertainty, hedged or mixed judgement.\\
16. naturalness\_circular: Bare assertion that it seems natural/human/real or unnatural, with no further cue. Circular restatement of the verdict.

Explanations:\\
1. \textquotedbl{}<explanation 1>\textquotedbl{}\\
2. \textquotedbl{}<explanation 2>\textquotedbl{}\\
\ldots{}

Return \{\textquotedbl{}results\textquotedbl{}:[\{\textquotedbl{}n\textquotedbl{}:1,\textquotedbl{}codes\textquotedbl{}:[..],\textquotedbl{}direction\textquotedbl{}:\textquotedbl{}..\textquotedbl{},\\
\hspace*{1em}\textquotedbl{}specificity\textquotedbl{}:\textquotedbl{}..\textquotedbl{},\textquotedbl{}hostility\_reading\textquotedbl{}:\textquotedbl{}..\textquotedbl{},\\
\hspace*{1em}\textquotedbl{}informality\_reading\textquotedbl{}:\textquotedbl{}..\textquotedbl{}\}, \ldots{}]\} with one entry per explanation.
\end{quote}

\end{document}